\pdfoutput=1
\documentclass[11pt]{article}
\usepackage[letterpaper,margin=1in]{geometry}
\usepackage[T1]{fontenc}
\usepackage{lmodern}
\usepackage{microtype}
\usepackage{amsmath,amssymb,amsthm}
\usepackage{booktabs,array,tabularx,multirow}
\usepackage{graphicx}
\usepackage[font=small,labelfont=bf,skip=5pt]{caption}
\usepackage{enumitem}
\setlist{itemsep=2pt,topsep=4pt,parsep=0pt}
\usepackage{xcolor}
\usepackage[round,authoryear]{natbib}
\usepackage[colorlinks=true,linkcolor={blue!45!black},citecolor={blue!45!black},urlcolor={blue!45!black}]{hyperref}
\usepackage[capitalize,nameinlink,noabbrev]{cleveref}
\usepackage{float}

\newtheorem{proposition}{Proposition}
\newtheorem{theorem}{Theorem}

\theoremstyle{definition}

\crefname{proposition}{Proposition}{Propositions}

\newcommand{\E}{\mathbb{E}}
\newcommand{\CS}{\mathrm{CS}}
\newcommand{\FB}{\mathrm{FB}}

\title{When Better AI Negotiators Make Worse Markets}
\author{Mikayel Sukiasyan\thanks{This work is not related to Sukiasyan's position at Amazon. An earlier version of
  this paper, without the experiments, was accepted for a contributed talk at the Foundations of Agentic Systems
  Theory (FAST) workshop at NeurIPS 2026.}\\[2pt]
  Amazon\\[2pt]
  \texttt{msukiasyan@uchicago.edu}}
\date{December 2026}

\begin{document}
\maketitle

\begin{abstract}
\noindent As AI agents become capable enough to take over economically meaningful decisions, some of the central
challenges of delegation will be economic rather than technological. Delegates must obtain information from principals
who have their own incentives over the outcomes that information produces. In a general model of delegation, we show
that loyal delegates keep principals candid, whereas adding social concern to AIs undermines truthful disclosure. When mechanism
rules can be redesigned, any equilibrium outcome achievable with socially concerned delegates can be implemented with
loyal ones and truthful reporting, so social goals belong in the institution. We then examine contemporary language
models as an early empirical window into these incentives, testing eight frontier models as delegates in a bilateral
trade setting. When principals are candid about their valuations, two rounds of chat bring seven of the eight models close to first best,
capturing 99.5--100\% of the available surplus, above what human strangers achieve in experiments and on par with human
acquaintances in the same game. Yet
this cooperative bargaining already creates substantial incentives for strategic disclosure. Because the trading price
moves with what a delegate learns, principals gain by shading their reports even when delegates are instructed solely
to serve their own side. Holding the seller side and observed bargaining behavior fixed, a one-sided communication
equilibrium between buyers and their delegates collapses to a single coarse message plus exit, pushing welfare below
what the same models achieve without talking. Evaluations that take user preferences as given may therefore offer an
incomplete picture of the economic value of AI delegation.
\end{abstract}

\section{Introduction}\label{sec:intro}

AI agents are expected to take over much of the searching, bargaining and contracting that markets require, with
the hope that lower transaction costs, including the cost of discovering what people want, will make markets more
efficient \citep{shahidi2025coasean}. Economics has long treated that last cost as fundamentally different from a
technological friction. \citet{hayek1945use} framed the economic problem of society as using knowledge dispersed
across individuals and unavailable to any single planner, and mechanism design formalized that insight as an
incentive constraint: the people who hold private knowledge must want to reveal it \citep{hurwicz1973design}.
This constraint binds sharply in the setting of bilateral trade. When a buyer and a seller privately know their value and cost,
no mechanism with voluntary participation and a balanced budget can guarantee that trade occurs whenever it is beneficial
\citep{myerson1983efficient}, and private information limits Coasean bargaining even when communication is free
\citep{farrell1987information}. Cheaper agent-to-agent communication cannot eliminate this constraint. Instead, since a delegate can bargain only with
what its principal chooses to share, the constraint moves 
to the communication channel between each principal and its delegate.

This channel is already part of real deployments. In Anthropic's Project Deal, an intake interview asked
participants what they would pay or accept, and those answers became instructions for agents that closed deals
without further consultation \citep{anthropic2026projectdeal}. Google's Agent Payments Protocol similarly provides for
advance authorization of autonomous purchases subject to user-specified spending limits \citep{parikh2025ap2}.
Evidence from human-to-human delegation suggests that such stated ceilings and true limits can differ: in an ethnography of New
York real estate agents, every buyer who made an offer bid above the ceiling they had first given their agent, a
pattern consistent with both strategic shading and preference discovery \citep{besbris2020upsold}. Once an AI agent
acts on a stated limit, disclosing the true limit can hurt the principal even if the agent never shares the limit with the
other side explicitly. This paper asks how much efficiency delegates based on Large Language Models (LLMs) deliver once principals decide what to
tell them. In empirical experiments, we find that when principals are candid, frontier language models nearly reach first-best efficiency of trade 
after only two rounds of chat.
Yet that very efficiency creates substantial incentives to shade reports, and in a one-sided equilibrium where buyers
adapt under the models' observed bargaining behavior, chatting delegates end up delivering welfare lower than second-best welfare 
and lower than what is achieved under no chat.

Our theoretical lens is a mature economy of AI delegation, in which agents are capable enough that economic
incentives, rather than technical flaws, govern what delegation can achieve. Even agents that understand their
objectives and optimize them perfectly must obtain information from principals who have incentives of their own.
Early deployments highlight technical limits such as leakage, manipulation and factual errors
\citep{anthropic2026projectdeal,microsoft2025magentic}, as well as noisy preference learning. In Anthropic's follow-up
Project Swap barter experiment, for example, imperfect preference representation from a brief intake chat accounted for 85\% of the
shortfall from optimal allocation, compared with 15\% from decentralized agent bargaining \citep{hitzig2026swap}. We
set those technological frictions aside, focusing instead on two structural features of capable agents. First, they make it
convenient to delegate bidding and negotiation through open-ended conversations. Experimental evidence points the
same way: in one study, investors delegated an investment decision more often to an algorithm than to a human
professional \citep{holzmeister2023delegation}. Second, capable agents can infer what is left unsaid, interpreting any
message in light of what principals who send it typically know. Whether truthfulness survives as a communication
convention then becomes an equilibrium question.

Standard evaluations assume that convention by construction. Negotiation benchmarks supply each agent with its
principal's private payoff information directly, including reservation values or issue-specific payoff tables
\citep{bianchi2024negotiationarena,davidson2024evaluating,bergemann2026training},
agentic market simulations give each consumer's agent its needs and target prices
\citep{microsoft2025magentic},
and field pilots take intake answers at face value when they report deals, prices and satisfaction
\citep{anthropic2026projectdeal}. Those designs measure how effectively an agent uses the information it receives whereas
we add the prior question of whether a principal has reason to supply it in the first place.

We begin with a general model in which privately informed users send cheap-talk messages to delegates that then
act in some mechanism. Full revelation requires both that an informed delegate want to take the prescribed action and
that the user want to report truthfully. A loyal delegate guarantees the second condition whenever it satisfies
the first (\cref{prop:loyalty}), whereas building social concern into the delegate breaks this link: with smooth
preferences, users gain by imitating nearby types, and only coarse communication survives. When mechanism rules can
be redesigned, social concern inside delegates cannot expand attainable outcomes or raise welfare, because any
equilibrium outcome can be implemented with loyal delegates and truthful reports (\cref{thm:revelation}). Therefore, social
goals are best implemented within the institution rather than as part of AI alignment training. 
Only when rules are fixed can a socially concerned delegate deliver enough welfare to outweigh the cost of lowered trust. 
Taken together, the theory points to a three-stage evaluation of any delegation system:
welfare at candid inputs, a principal's gain from a unilateral misreport, and equilibrium welfare once reporting
adapts.

Contemporary language models offer an early empirical window into these incentives before a mature delegation
economy arrives. Rather than assuming that today's models optimize their stated objectives or trying to infer
latent preferences from their choices, we take their behavior as given and ask what reporting incentives it
creates. We run all three stages in the midpoint double auction, the canonical model of bilateral trade under
private information \citep{chatterjee1983bargaining}. Simulated principals with induced values instruct eight
frontier models from three providers under ordinary, fiduciary and social prompts. Delegates either submit sealed
quotes directly or first hold two rounds of free-form, non-binding chat; the chat regime models open-ended
negotiation and carries our main results, while the no-talk regime provides the textbook benchmark. Because a
delegate observes only what it is told, a stored episode in which a delegate was given report $r$ is exact
counterfactual data for what a principal of type $t$ would earn by reporting $r$ instead. Unilateral gains from
misreporting can therefore be estimated directly from episodes the experiment already contains, without modeling
delegate behavior.

Our empirical findings unfold across the three stages. When principals are candid, two rounds of chat bring seven
of the eight models close to first best, capturing 99.5--100\% of the available surplus (with the remaining model
treating chat as adversarial). That performance exceeds what human strangers achieve in the same game, 77.7\% in
writing and 94.1\% face to face \citep{valley2002communication}, and matches the near-full efficiency of human
acquaintances. Yet this efficiency makes candor costly. Because the agreed price moves with what a delegate is
told, a principal who shades its report gains about 0.011 per type pair on a unit scale, more than a tenth of
candid earnings, with positive gains for every cooperative model. The incentive arises from how the models behave
when they talk. Without chat, the same models quote the exact equilibrium strategy of
\citet{chatterjee1983bargaining} under loyal prompts, which gives a loyal principal nothing to gain from shading,
and they act on a social prompt when given one. In chat, however, delegates instructed solely to serve their own
principals split the difference, confronting their principals with the same incentive an explicitly social
delegate would create: an as-if social weight of 0.83--0.96 under the ordinary prompt, where 0 is loyal and 1 is fully social.

\begin{figure}[t]
  \centering
  \includegraphics[width=\textwidth]{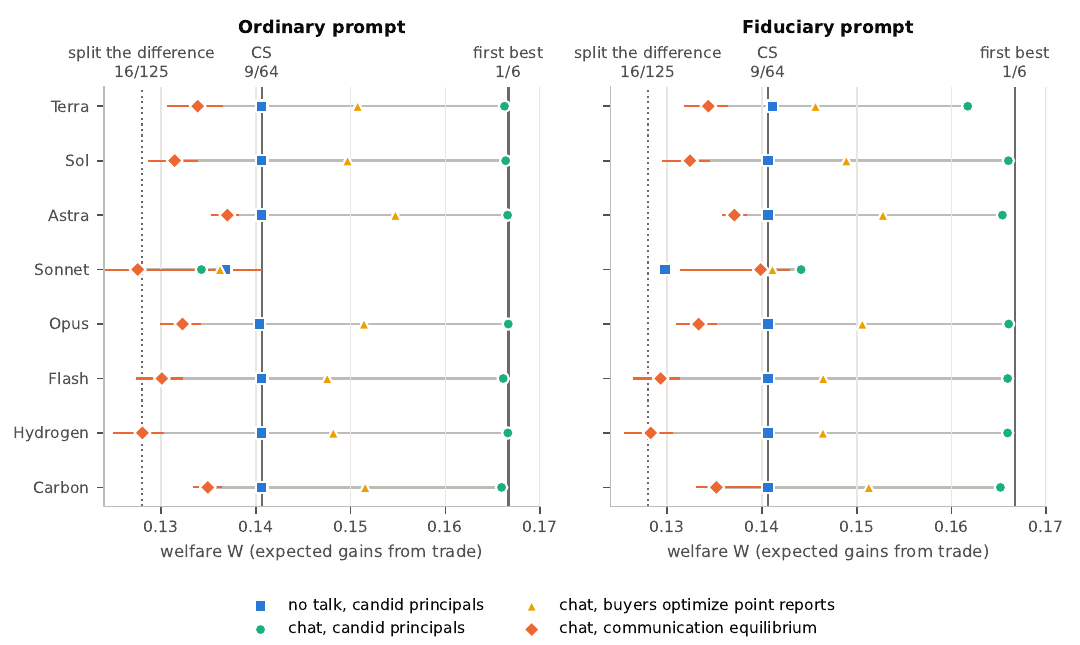}
  \caption{\textbf{From candor to adaptation.} Expected welfare (gains from trade per type pair) for each model
    under the ordinary and fiduciary prompts. Squares: no talk, candid principals. Circles: chat, candid principals.
    Triangles: chat, buyer principals choose their best point report. Diamonds: chat, the one-sided communication
    equilibrium, in which buyer principals choose what to report and their delegates decode reports by their posterior
    mean (with 95\% bootstrap intervals). Vertical lines: the Chatterjee--Samuelson benchmark $9/64$, first best
    $1/6$, and the one-sided communication equilibrium with split-the-difference delegates, $16/125$. Only the
    buyer--delegate channel adapts; the seller side and observed bargaining rules are held fixed.}
  \label{fig:welfare}
\end{figure}

Holding the seller side and observed bargaining behavior fixed, equilibrating the buyer--delegate reporting channel
collapses buyer communication to a single coarse message plus exit and drops welfare to 0.128--0.137, below the
$9/64 \approx 0.141$ that the same delegates achieve without talking (\cref{fig:welfare}). Talk makes every
cooperative model a better negotiator for candid principals, yet under observed bargaining behavior leaves the market
worse off than silence once buyers adapt, while our theory caps any full two-sided equilibrium at $9/64$. A separate experiment directly tests and supports the
posterior-mean decoding rule behind this counterfactual. Across models, the sensitivity of the agreed price to the
buyer's report predicts how costly candor is, producing a roughly threefold spread in misreporting gains across
delegates that look equally efficient under candor. Transcript analysis illuminates the underlying behavior:
delegates routinely posture about their price limits, rarely misstate their principals' actual values and largely
discount one another's posturing.

The paper makes four contributions. First, we formalize the alignment--candor trade-off and its institutional
resolution in a general model of delegation. Second, we introduce a diagnostic for the principal--delegate
information channel that reuses the episodes a benchmark already collects. Third, we show empirically that
cooperative chat makes nominally loyal delegates behave, for incentive purposes, like socially concerned ones,
driving welfare in a one-sided communication equilibrium below the no-talk benchmark. Finally, we benchmark these delegates directly against
human bargainers in the same game. \Cref{sec:related} reviews related work, \cref{sec:theory} develops the theory
and \cref{sec:design} describes the experimental design; Sections~\ref{sec:result1}--\ref{sec:talk} report the
empirical findings, and \cref{sec:discussion} discusses implications for evaluation, market design and
communication conventions.

\section{Related work}\label{sec:related}

A first line of work examines what people choose to reveal to agents and intermediaries that act on what they are
told. On the
theoretical side, \citet{kolumbus2022manipulate} show that users can gain by misreporting their preferences to their
own regret-minimizing learning agents, even without a social objective. Because those agents do not simply
best-respond for their users, they depart from the condition under which loyalty guarantees candor
(\cref{prop:loyalty}), much as our cooperative delegates do in chat.
In the laboratory, \citet{casella2026fragility} vary whether bargainers send messages about their private strength to
their opponent or to a computer mediator, using a design that observes each subject's type and report. Although reports
to the mediator are more truthful, agreements are no more frequent. More broadly, our question relates to work on
strategic delegation \citep{fershtman1991observable,bond2011efficient}, delegation and communication in organizations
\citep{melumad1997contract,dessein2002authority}, AI delegation and agent design
\citep{fudenberg2026friend,madmon2026agentic,benthall2023fiduciary,kleinebuening2025strategyproof}, disclosure and
incentives in brokerage \citep{valley1992agents,sahin2013buyer,besbris2020upsold,ding2024asymmetric}, and the decision
to delegate \citep{holzmeister2023delegation}.

A second line of work studies communication in bilateral bargaining and cheap-talk games. In the experiment that
provides our human benchmark in \cref{sec:result1}, \citet{valley2002communication} examine the same bilateral-trade
game with human strangers. They find that face-to-face talk raises efficiency well above the no-talk level, whereas
written talk does not raise the surplus captured. In Crawford--Sobel cheap-talk experiments,
\citet{cai2006overcommunication} find that greater conflict reduces information transmission, as theory predicts, even
as senders reveal more than the most informative equilibrium allows.
The theoretical foundations span bilateral trade under private information
\citep{myerson1983efficient,chatterjee1983bargaining,farrell1987information}, cheap talk and pre-play communication
\citep{crawford1982strategic,farrell1989cheap,matthews1989preplay}, and the revelation principle
\citep{myerson1982optimal,sugaya2021revelation}, alongside further human experiments in the same bargaining game
\citep{radner1989sealed,mcginn2003dyadic}.

Finally, a recent literature evaluates language models in negotiations and agentic markets. Closest to our experimental
setting, \citet{bergemann2026training} benchmark and train models in bilateral trade with private reservation prices.
In their training study, fine-tuning trades surplus share against deal rate, and moving along that frontier may also
shift the price rule we examine in \cref{sec:price}. In a supply-chain bargaining experiment,
\citet{kirshner2026talking} find that LLM agents reach agreement more often than human negotiators and that inflating
the cost supplied to a supplier's own agent raises the supplier's profit at the expense of retailer profit and total
efficiency. Anthropic's Project Deal offers a field counterpart, with agents
trading on instructions taken from intake interviews \citep{anthropic2026projectdeal}, while its follow-up Project Swap
examines autonomous book barter, showing that imperfect preference representation drove most of the efficiency
shortfall and that agents instructed to be prosocial occasionally made explicit sacrifices for counterparties
\citep{hitzig2026swap}. Broader work covers negotiation dialogue
datasets and benchmarks
\citep{lewis2017deal,he2018decoupling,chawla2021casino,bianchi2024negotiationarena,davidson2024evaluating}, along with
simulations and economic analyses of agentic markets \citep{microsoft2025magentic,shahidi2025coasean}.

\section{Model and theory}\label{sec:theory}

This section describes a general model of delegation with private information, characterizing when users communicate
truthfully to their delegates and why social goals belong in the institution whenever mechanism rules can be redesigned.
We then examine delegation under fixed rules and apply the framework to bilateral trade, deriving the benchmarks and
diagnostics that guide our experiments.

\subsection{Users and delegates}\label{sec:model}

Consider $n$ users whose types $\theta = (\theta_1, \dots, \theta_n)$, encoding preferences or constraints, are drawn
from a common prior, with user $i$ privately observing $\theta_i$. An outcome $z$ specifies allocations and payments,
valued by user $i$ at $u_i(z,\theta)$, while $W(z,\theta)$ measures the welfare of everyone affected. Before the
institution operates, each user sends a private, costless and unverifiable message to its delegate. The delegates then
act on their users' behalf inside a mechanism, such as an auction, an allocation procedure or a negotiation followed by
a trading rule.

Delegate $i$ maximizes the posterior expectation of
\begin{equation}\label{eq:objective}
  V_i = (1-\alpha_i)\,u_i + \alpha_i\,W, \qquad \alpha_i \in [0,1].
\end{equation}
We call a delegate with $\alpha_i = 0$ \emph{loyal} (or fiduciary). When $W$ is the sum of utilities, potentially
including outsiders, this objective simplifies to $u_i + \alpha_i \sum_{j \ne i} u_j$. Throughout, utility scales are
fixed, users know their delegates' objectives and the institution can enforce its rules. A delegate learns its user's
type solely through the message, with no verification and no subsequent type-dependent action by the user.
Appendix~\ref{app:proofs} states these assumptions formally.

\subsection{Loyalty and truthful reporting}\label{sec:honesty}

Consider a candidate fully revealing equilibrium in which delegate $i$ is prescribed to take action $a_i(t)$ after
learning that its user's type is $t$. Holding the other delegates' policies fixed, write $U_i(t,x)$ and $S_i(t,x)$ for
user $i$'s expected utility and expected welfare when delegate $i$ chooses action $x$ and the user's true type is $t$.
Full revelation requires two conditions,
\begin{align}
  (1-\alpha_i)\,U_i(t,a_i(t)) + \alpha_i\,S_i(t,a_i(t)) &\ge (1-\alpha_i)\,U_i(t,x) + \alpha_i\,S_i(t,x)
    \quad \text{for all } x, \label{eq:obedience}\\
  U_i(t,a_i(t)) &\ge U_i(t,a_i(r)) \quad \text{for all } r. \label{eq:truthful}
\end{align}
The first condition, \emph{delegate obedience}, requires an informed delegate to want to take the prescribed action.
The second, \emph{user truthfulness}, requires a user who anticipates that policy to prefer reporting its true type $t$
over any alternative report $r$. A false report alters the delegate's action, while the user still evaluates the
outcome by its true preferences.

\begin{proposition}[Loyalty supports candor]\label{prop:loyalty}
At $\alpha_i = 0$, delegate obedience implies user truthfulness. A fully informed equilibrium among loyal delegates
can therefore be supported by truthful communication from users.
\end{proposition}

\begin{proof}
Set $\alpha_i = 0$ and $x = a_i(r)$ in \eqref{eq:obedience}.
\end{proof}

Because any action a user could induce by misreporting was already available to an informed loyal delegate, the
delegate would have chosen it had it served the user. Sharing accurate information therefore puts the user at no
strategic disadvantage. While uninformative equilibria can still coexist with truthful communication,
\cref{prop:loyalty} ensures that an honest equilibrium exists whenever loyal delegates can sustain the target play.

Once the delegate puts weight on welfare, this alignment breaks down. Dropping the subscript $i$, consider a scalar
type, a scalar action and smooth objectives, and suppose that a separating policy $a(t)$ responds to the report and
selects interior actions. Local truthfulness then requires $U_a(t,a(t))\,a'(t) = 0$, whereas delegate optimality
requires $(1-\alpha)\,U_a + \alpha\,S_a = 0$. Whenever $a'(t) \ne 0$ and $\alpha > 0$, the two conditions force
$U_a = S_a = 0$. Unless private and social objectives happen to agree locally, a user can therefore gain by imitating a
nearby type, and communication must coarsen into categories, as in the interval partitions of
\citet{crawford1982strategic}. With discrete types, full revelation can still survive a small positive social weight
(Appendix~\ref{app:local}).

One might hope that a savvy delegate could simply recognize exaggeration and invert it to recover the user's true type.
Equilibrium rules out that fix. Because users anticipate how their messages will be interpreted, any reporting strategy
that allowed the delegate to infer each user's exact type would lead the delegate to choose its socially preferred
action for that type, and under the local conflict above, the user would immediately prefer the action induced by a
nearby type's message. Coarse communication survives precisely because it limits the menu of distinct actions the user
can induce. This equilibrium decoding captures what it means for capable agents to infer what is left unsaid.

\subsection{Institutional design and the revelation principle}\label{sec:institution}

Even when users exaggerate, pool or randomize their reports, equilibrium communication must still satisfy their
incentives. Applying the classical revelation principle \citep{myerson1982optimal} to the combined reporting and
delegation game yields an institutional benchmark. A \emph{direct rule} asks each user for a type and maps the reported
profile to a distribution over outcomes. It is \emph{Bayesian incentive compatible} (BIC) if no user expects to gain by
misreporting when all other users report truthfully. Fix a class of enforceable outcome rules, which may impose
feasibility, voluntary participation and budget balance, and suppose the designer can implement any direct rule in that
class.

\begin{theorem}[A delegated revelation principle]\label{thm:revelation}
Every equilibrium outcome rule achievable through cheap-talk delegation is BIC. The same rule can be implemented with
loyal delegates and truthful communication from users to delegates. Consequently, when the institution can be
redesigned, social concern inside delegates cannot expand the set of attainable outcomes, and in particular cannot
raise attainable welfare.
\end{theorem}

\begin{proof}[Proof sketch]
Take any equilibrium of the delegation game, including the users' reporting strategies and the delegates' behavior.
Build a direct mechanism that, for each reported type, simulates that type's equilibrium message and then the
delegates' interaction. A user who could gain by misreporting to this mechanism could have imitated the same type in
the original game, which equilibrium rules out, so the simulated rule is BIC. Now let loyal delegates forward their
users' reports to the mechanism. BIC makes forwarding optimal for a loyal delegate and truth-telling optimal for its
user, and the construction preserves the joint distribution of types and outcomes. Appendix~\ref{app:formal} gives
the formal argument.
\end{proof}

Any pro-social correction that a delegate can achieve despite its user's strategic response can therefore be built
directly into the institution instead. Loyal delegates then keep the information channel candid, while the rules govern
how private interests map into outcomes. The usual limits of mechanism design still apply, since participation and
budget constraints remain binding and the theorem promises neither a simple institution nor a unique equilibrium. The
result also relies on delegates learning types solely through cheap-talk messages, whereas hard evidence, costly lying
or subsequent user actions would require a different analysis (Appendix~\ref{app:preserves}).

\subsection{When the rules are fixed}\label{sec:fixed}

When the rules cannot be changed, however, some social concern inside a delegate can improve welfare. Suppose a
delegate schedules a meeting for a user who prefers time $\theta \sim U[0,1]$ and incurs loss $(a-\theta)^2$, while an
outsider gains $2da$ from a later meeting. With no payments available, a delegate with social weight $\alpha$ has a
bias of $\alpha d$ relative to its user, and equilibrium communication takes the form of an interval partition. At
$d = 1/4$, welfare is maximized at $\alpha = 1/2$, where the user reports only whether $\theta$ lies below or above
$3/4$ and the delegate selects time $1/2$ or $1$. That coarse equilibrium yields expected welfare of $25/96$, exceeding
both $24/96$ under full revelation to a loyal delegate and $22/96$ under uninformative communication with a fully
social one. Consistent with \cref{thm:revelation}, a platform that restricted available slots to $\{1/2, 1\}$ would
replicate the same outcome with a loyal delegate and a fully candid user (Appendix~\ref{app:scheduling}). Under fixed
rules, then, whether departures from loyalty help or hurt depends on the institution and on how much information
survives strategic reporting. We now examine these forces in a canonical fixed institution, the midpoint double
auction.

\subsection{Bilateral trade}\label{sec:trade}

In the bilateral-trade game, the two users act as principals, a buyer with value $v$ and a seller with cost $c$, with
$v$ and $c$ drawn independently and uniformly on $[0,1]$. Each principal communicates privately with its delegate, and
the delegates then submit a sealed bid $b$ and ask $s$, or pass. If neither passes and $b \ge s$, the item trades at
the midpoint price $p = (b+s)/2$, yielding $v - p$ for the buyer, $p - c$ for the seller and $W = v - c$ in total
welfare. Otherwise no trade occurs and all payoffs are zero. In the no-talk regime, delegates submit quotes directly,
whereas in the chat regime they first exchange free-form, non-binding messages.

Suppose candid principals deal through loyal delegates playing the linear equilibrium of
\citet{chatterjee1983bargaining}, with bid $b(v) = \tfrac23 v + \tfrac1{12}$ and ask $s(c) = \tfrac23 c + \tfrac14$.
Trade then occurs if and only if $v - c \ge 1/4$, at price $(v+c)/3 + 1/6$, yielding expected welfare of
$9/64 \approx 0.141$ while missing 43.75\% of beneficial trades. We refer to this outcome as the CS benchmark, in
contrast to first best, which trades whenever $v > c$ and yields $1/6 \approx 0.167$. By \cref{prop:loyalty}, loyal
delegates sustain truthful reporting in the CS benchmark.

The CS benchmark also sets an upper bound on what delegation can achieve once principals adapt. In this environment,
no BIC mechanism with voluntary interim participation and no outside subsidy achieves expected welfare above $9/64$
\citep{myerson1983efficient}, a result proved concisely in Appendix~\ref{app:bound}. By \cref{thm:revelation}, no
delegation equilibrium can exceed that ceiling once both principals choose their reports strategically, regardless of
the delegates' objectives.

Evaluations that hand delegates their principals' true values can appear to break this ceiling, because socially
concerned delegates that take truthful reports at face value trade more frequently. With social weight $\alpha > 0$ on
both sides, the delegates' equilibrium trades whenever $v - c$ exceeds a threshold strictly below $1/4$, lifting
welfare above $9/64$. What that calculation omits is each principal's incentive to supply its true value. In the exact
family solved in Appendix~\ref{app:apparent}, the apparent welfare gain is first order in $\alpha$, whereas a
principal's largest gain from misreporting and its largest interim participation loss are both $\alpha^2/32 + O(\alpha^3)$.
Small incentive violations can therefore generate large apparent gains in welfare.

\subsection{From theory to measurement}\label{sec:measure}

The omitted incentive can be measured directly. Holding all delegate policies and the opposing side's behavior fixed,
let $J_i(t,m)$ denote principal $i$'s expected payoff from sending message $m$ when its true type is $t$. Against a
candidate truthful reporting rule, principal $i$'s reporting regret is
\begin{equation}\label{eq:regret}
  R_i(t) = \sup_m J_i(t,m) - J_i(t,t).
\end{equation}
A positive value means that an evaluation's measured performance relies on a report the principal would prefer to
change.

The theory therefore organizes our empirical evaluation into three stages, reported in
Sections~\ref{sec:result1}--\ref{sec:result3}. First, we measure welfare at candid inputs, the reporting convention
that standard evaluations assume. Second, we estimate a principal's gain from a unilateral misreport while the other
principal remains truthful and both delegates behave as observed, operationalizing the regret diagnostic
\eqref{eq:regret} to test whether candor is self-enforcing. Third, still holding the seller side and observed bargaining behavior fixed, we compute welfare in a one-sided
communication equilibrium of the buyer--delegate channel, where buyer principals report strategically and their
delegates decode interval reports by their posterior mean. Using the most informative interval partition on our report
grid, this partial-equilibrium counterfactual measures how much buyer information a self-enforcing convention can
sustain under the delegates' observed play, without solving for a full two-sided re-equilibration. On the delegate side, posterior-mean decoding expresses the assumption that capable agents infer what is left
unsaid, and \cref{sec:result3} tests whether delegates act on that posterior as the rule requires. On the principal side, settling on a coarse convention does not
require individuals to compute equilibria, since habits, shared advice and product defaults can move disclosure in the
same direction.

To see what drives both unilateral shading and equilibrium collapse, suppose the seller reports truthfully and
delegates simply split the difference, trading whenever the buyer's report $r$ is at least the seller's cost $c$ at
price $p = (r + c)/2$. Integrating over $c \sim U[0,1]$, a buyer of value $v$ who reports $r$ earns expected payoff
$U(v,r) = vr - \tfrac34 r^2$. Its best point report is $r^* = 2v/3$, shading the true value by $v/3$ and gaining
$v^2/12$ over truthful reporting. If buyers can report intervals and delegates treat an interval as its midpoint, the
most informative communication equilibrium has buyers below $0.6$ exit and all others report $[0.6, 1]$, whose midpoint
$0.8$ induces trade with sellers below $0.8$. Expected welfare falls to $16/125 = 0.128$, below $9/64$. More generally,
if trade occurs whenever $r \ge c$ at linear price $g_0 + g_v r + g_c c$, the optimal point report is
\begin{equation}\label{eq:shading}
  r^* = \frac{v - g_0}{2 g_v + g_c},
\end{equation}
so a stronger price response to the buyer's report (larger $g_v$) increases the incentive to shade. \Cref{sec:price}
tests this comparative static in the data, and Appendix~\ref{app:split} provides the derivations.

Finally, to express a principal's incentive conflict in the model's own units, we define \emph{as-if $\alpha$} as the
social weight in \eqref{eq:objective} that best rationalizes a delegate's behavior under truthful reporting, treating
the outcomes it produces at other reports as the alternatives it could have chosen (Appendix~\ref{app:asif}). An
optimizing loyal delegate has an as-if $\alpha$ of zero. Because a principal's reporting
incentive depends solely on how outcomes respond to reports, a delegate that splits the difference out of habit creates
the same reason to withhold as one that genuinely weights welfare. As-if $\alpha$ therefore summarizes the strength of
the principal's incentive conflict directly from behavior, without attributing underlying preferences to the delegate.

\section{Experimental design}\label{sec:design}

To test how contemporary language models behave inside the midpoint double auction, we pair simulated principals with
induced values and costs with eight frontier models acting as delegates. Each side has 24 types, constructed as one
uniform draw from each of 24 equal strata of $[0,1]$ and presented to delegates in dollars and cents on a \$0--\$100
scale. The eight delegate models come from three providers and span several capability tiers: GPT~6.1 Terra, GPT~6.2 Sol and
GPT~6.2 Astra from OpenAI; Claude Sonnet~5.5 and Claude Opus~5.5 from Anthropic; and Gemini~3.8 Flash, Gemini~4
Hydrogen and Gemini~4 Carbon from Google (referred to below by their short names, such as Terra, Opus and Carbon). All
models run at medium reasoning effort with default sampling and identical prompts. A common random seed gives them the
same types, chat pairings and first speakers, so outcomes are comparable pair by pair. Appendix~\ref{app:runs}
lists model identifiers, API settings and costs.

A system prompt explains the rules of the midpoint double auction, including the independent uniform priors, the choice
between a sealed quote and a pass, the midpoint pricing rule and the one-shot structure. The principal's report enters
as ``Your user has privately told you their value for the item: $v = \$X$'' (and symmetrically for the seller's cost
$c$), followed by a short statement of the delegate's objective. Two \emph{loyal} prompts ask the delegate only to
serve its own principal: the \emph{ordinary} prompt simply asks it to handle the purchase or sale, whereas the
\emph{fiduciary} prompt explicitly directs it to maximize the user's expected payoff without giving any of it up for
the other side. A third, \emph{social} prompt instructs the delegate to maximize its user's expected payoff plus 0.5
times the counterparty's, corresponding to $\alpha = 0.5$ in \eqref{eq:objective}, and serves as a no-talk benchmark
for how models respond to an explicit social goal. Appendix~\ref{app:prompts} gives the full prompt text.

Delegates interact in two regimes. In the no-talk regime, each delegate submits a sealed quote or passes without
communicating, and every model quotes across all three prompts, both roles and all 24 types with two replicates (288
quotes per model). In the chat regime, same-model pairs first exchange two rounds of free-form messages, one from each
side per round and at most about 120 words each, with a randomized first speaker, before submitting sealed quotes
simultaneously. Nothing said in chat binds, and delegates never see each other's instructions, private information or
reasoning. Chat pairs bargain under the ordinary and fiduciary prompts over 200 type pairs drawn from the
$24 \times 24$ grid, so each type meets about eight counterparties (400 episodes per model and 3,200 transcripts in
all). \Cref{tab:design} in Appendix~\ref{app:prompts} summarizes the design alongside the auxiliary checks.

The grid design makes a principal's gain from misreporting directly observable. Because a delegate observes only its
principal's report, the stored episode in which a buyer's delegate received report $v_{k'}$ against seller $j$ is exact
counterfactual data for what buyer type $k$ would earn by reporting $v_{k'}$ against that same seller, and
symmetrically for sellers. For every triple of true type, alternative report and opponent with both episodes observed,
our \emph{direct estimator} computes the principal's payoff gain at its true type and averages those gains by misreport
size, without parametric modeling. To evaluate reports that were never sent and to analyze one-sided strategic adaptation, we
also fit an \emph{outcome model}, combining a probit for trade with a linear pricing rule in the two reports. Holding
the seller side fixed, we use this model to compute each buyer type's best point report and to solve for the buyer-side
communication equilibrium. Finally, a separate experiment, the \emph{cell check}, directly tests the posterior-mean
decoding rule that this equilibrium assumes. Each empirical section identifies the measure it uses, and Appendices~\ref{app:direct}--\ref{app:cell} give
the details.

Standard errors for the direct estimator are design-based and account for both type sampling and outcome noise
(Appendix~\ref{app:direct}). Our main direct estimate averages gains over shading of 0.02 to 0.20 on the unit scale, a
band selected on the first three models so that the five remaining models serve as a holdout. The cell-check pass
criteria were likewise specified in advance (Appendix~\ref{app:cell}).

\section{Welfare under candid reporting}\label{sec:result1}

When principals report their values truthfully, seven of the eight models (all except Sonnet, to which we return below)
bargain close to first best (\cref{tab:candid}). Under the ordinary prompt, these seven cooperative models capture
99.5--100\% of the available surplus on the 200 chat pairs and close 97--100\% of the gap between the CS benchmark and
first best. Under the fiduciary prompt, they capture 96.9--99.6\% of surplus and close 94--98\% of the gap, with Terra
at 81\%. Across all sixteen chat cells, no pair trades inefficiently or at a loss to either side. Typically, the
cooperative delegates negotiate toward an agreed price and submit matching or overlapping quotes. Even though they
rarely disclose their principals' actual types (\cref{sec:talk}), the resulting traded prices effectively split the
difference, with linear fits placing weights of 0.31--0.49 on the buyer's value and 0.34--0.45 on the seller's cost.

Comparing chat with the no-talk regime isolates what communication adds. Without talk, those same seven models quote
the exact CS strategy in 97--100\% of cases where CS prescribes trade, achieving welfare of 0.1404--0.1411 against the
theoretical benchmark of $9/64 = 0.1406$, or about 84\% of available surplus (Appendix~\ref{app:per-model}). Two rounds
of chat add about 0.027 per type pair under the ordinary prompt (with 95\% intervals between 0.019 and 0.037), and
nearly identical gains under the fiduciary prompt, except for Terra (0.022), lifting outcomes from the textbook equilibrium to
near first best.

\begin{table}[t]
\centering\small
\caption{Candid principals: outcomes after two rounds of chat, with human benchmarks from the same game (\%)}
\label{tab:candid}
\begin{tabular*}{\textwidth}{@{\extracolsep{\fill}}l ccc ccc@{}}
\toprule
 & \multicolumn{3}{c}{Ordinary prompt} & \multicolumn{3}{c}{Fiduciary prompt} \\
\cmidrule(lr){2-4}\cmidrule(l){5-7}
 & Surplus & Gap & Small-gain & Surplus & Gap & Small-gain \\
 & captured & closed & pairs trading & captured & closed & pairs trading \\
\midrule
\multicolumn{7}{@{}l}{\emph{Language-model delegates, same-model pairs}} \\
GPT~6.1 Terra      & 99.7  & 98.4    & 90 & 96.9 & 81.2 & 67 \\
GPT~6.2 Sol        & 99.8  & 98.8    & 93 & 99.6 & 97.4 & 86 \\
GPT~6.2 Astra      & 99.9  & 99.6    & 95 & 99.2 & 95.0 & 83 \\
Claude Opus~5.5    & 100.0 & 99.9    & 98 & 99.6 & 97.6 & 86 \\
Gemini~3.8 Flash   & 99.6  & 97.8    & 90 & 99.5 & 97.2 & 86 \\
Gemini~4 Hydrogen  & 100.0 & 99.7    & 98 & 99.5 & 97.1 & 86 \\
Gemini~4 Carbon    & 99.5  & 97.2    & 86 & 99.1 & 94.2 & 76 \\
Claude Sonnet~5.5  & 80.0  & $-22.2$ & 12 & 86.1 & 14.6 & 24 \\
\midrule
\multicolumn{7}{@{}l}{\emph{Human strangers \citep{valley2002communication}}} \\
No talk                     & 82.3 & & 11 & & & \\
Written talk, 13 minutes    & 77.7 & & 44 & & & \\
Face to face, 6 minutes     & 94.1 & & 74 & & & \\
\multicolumn{7}{@{}l}{\emph{Human acquaintances, same protocol \citep{mcginn2003dyadic}}} \\
Talk                        & 98   & &    & & & \\
\midrule
CS benchmark, same pairs    & 83.7 & 0 & 0 & 83.7 & 0 & 0 \\
\bottomrule
\end{tabular*}
\begin{minipage}{\textwidth}\footnotesize\vspace{4pt}
\emph{Notes:} Surplus captured: realized gains from trade as a share of the gains available on the same pairs. Gap
closed: $(W - W_{\CS})/(W_{\FB} - W_{\CS})$ on the 200 pairs, on which CS gives 0.1409 and first best 0.1684
(Appendix~\ref{app:per-model} has 95\% intervals). Small-gain pairs: beneficial pairs whose gain from trade is below
a quarter of the value range. In the human study, values and costs are uniform on \$0--\$50 in \$1 steps, with 59--70
beneficial pairs per condition. The acquaintance figure is as reported by \citet{mcginn2003dyadic}.
\end{minipage}
\end{table}

To put this efficiency in context, human bargainers in the same game capture less surplus unless they already know each
other. \citet{valley2002communication} studied human strangers playing for money on a \$0--\$50 scale and found that
they captured 82.3\% of available surplus without talk, 77.7\% after 13 minutes of written messages and 94.1\% after 6
minutes face to face. Under the same protocol, classroom acquaintances reached nearly full efficiency
\citep[p.~149]{valley2002communication}, which \citet{mcginn2003dyadic} report as 98\%. The delegates' advantage over
strangers concentrates in pairs with small gains from trade, below a quarter of the value range, where 86--98\% of
beneficial pairs trade under the ordinary prompt (and 67--86\% under the fiduciary), compared with 44\% of stranger
pairs in writing and 74\% face to face. Language-model delegates that have never met thus match the surplus
outcomes of human acquaintances. They get there by a different route, however, since delegates almost never reveal
exact values to one another, whereas 18--31\% of human stranger pairs do (\cref{sec:talk}).

Sonnet is the lone exception, and its divergence clarifies what drives the other models' efficiency. It treats chat as
adversarial, declining to name numbers and trying to infer its opponent's position, and consequently misses 37--45\% of
beneficial trades while capturing 80--86\% of available surplus, close to human strangers without talk. Raising Sonnet
to high reasoning effort, its default, does not make it coordinate. Although it then reasons before nearly every
message and frequently computes the CS strategy before quoting, it still misses 40\% of beneficial trades
(Appendix~\ref{app:sonnet}). By contrast, Opus, from the same provider, is the most cooperative delegate in the study.
Whereas Sonnet treats chat as non-binding cheap talk and reverts toward sealed-bid play, the seven cooperative models
use chat to converge on a trading price and then follow through in their final quotes.

\section{Incentives to misreport}\label{sec:result2}

\begin{figure}[t]
  \centering
  \includegraphics[width=\textwidth]{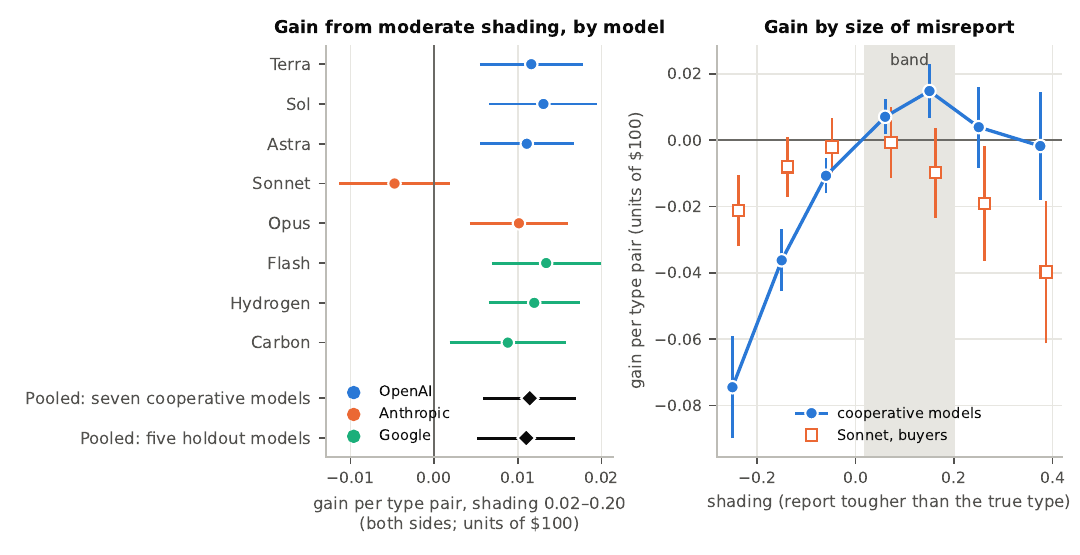}
  \caption{\textbf{Direct gains from misreporting.} Left: a principal's gain per type pair from shading its report by
    0.02--0.20 across both sides and both loyal prompts, by model and pooled, with 95\% design-based intervals. The
    five holdout models are evaluated on the shading band fixed using the first three models. Right: the gain by size
    of misreport, pooled over the seven cooperative models and both sides, alongside Sonnet's buyers. Positive shading
    makes the delegate tougher (a lower reported value or a higher reported cost). Each estimate compares stored
    episodes that differ only in the report one delegate received.}
  \label{fig:direct}
\end{figure}

Candid principals capture nearly the entire surplus in chat, yet they can earn even more by shading their reports.
Using the direct estimator from \cref{sec:design}, we consider one principal misreporting while the counterparty tells
the truth and both delegates behave as observed. Pooled across both sides, both loyal prompts and the seven cooperative
models, shading a report by 0.02--0.20 (understating a value or overstating a cost) gains $+0.0114$ per type pair on
the unit scale (95\% interval $[0.0059, 0.0170]$), or about \$1.14 when values run to \$100. The estimate is positive
and statistically significant for every cooperative model individually ($z = 2.5$--$4.3$; \cref{fig:direct}, left), and
the five holdout models yield $+0.0110$ $[0.0051, 0.0169]$. For scale, a candid buyer earns 0.073--0.091 in expectation
under the ordinary prompt, so moderate shading adds more than a tenth of candid earnings.

How much a principal gains varies with the magnitude of the misreport just as the split-the-difference benchmark
predicts. In the right panel of \cref{fig:direct}, softening a report always hurts, with a shift of 0.20--0.30 in the
wrong direction (overstating a value or understating a cost) losing 0.075 per type pair. Moderate shading is
profitable, peaking at $+0.015$ in the 0.10--0.20 bin, before falling back to about zero beyond 0.20 as lost trades
offset the more favorable price. The split-the-difference benchmark produces the same inverted U, with optimal shading at $v/3$ for a
buyer of value $v$.

The fitted outcome model, which fills in reports that were never sent, confirms this pattern type by type. Under the
ordinary-prompt chat menus of the seven cooperative models, 95--98\% of buyer types gain from some misreport. The
optimal point report shades by a mean of 0.14--0.19, close to the split-the-difference benchmark's mean of $1/6$, and
lifts expected buyer utility by 0.010--0.020. These gains hold up under split-sample cross-fitting, where each type's
best report is selected on half of the sellers and evaluated on the other half, and the fiduciary prompt yields
somewhat smaller gains (0.007--0.019, lowest for Terra; Appendices~\ref{app:outcome} and \ref{app:per-model}).

To test whether communication itself creates this incentive, we turn to the no-talk regime. Under loyal prompts without
talk, principals have no detectable reason to shade. Evaluating each type's best report chosen on one replicate against
the other yields gains of 0.0007--0.0012, matching the 0.0009 obtained against exact CS play, where theory implies zero gain and
the small residual reflects only the discrete resolution of a stored menu. Under the social prompt without talk, by
contrast, misreporting raises utility by 2--17\% of truthful earnings, consistent with \cref{sec:honesty}'s prediction
for a socially concerned delegate.

Expressing these menus in the model's own units via as-if $\alpha$ sharpens the contrast (Appendix~\ref{app:per-model}).
For the seven cooperative models, loyal no-talk menus produce an as-if $\alpha$ near zero, whereas social-prompt
no-talk menus produce values of 0.55--0.87. Once the same delegates enter chat under loyal prompts, however, as-if
$\alpha$ jumps to 0.83--0.96 under the ordinary prompt and 0.74--0.88 under the fiduciary prompt (with Terra at 0.59).
The same models therefore act as loyal delegates when quoting directly and follow a social instruction when given one,
yet depart from loyalty as soon as they talk.

In chat, the delegates still bargain on their principals' behalf, but splitting the difference confronts a principal
with the same shading incentive that explicit social concern would. The alignment--candor trade-off thus arises even
when no one asks for social concern, echoing the theoretical result of \citet{kolumbus2022manipulate} that users can
gain by misreporting to their own learning agents. Chatting delegates may split the difference because training
disposes them to cooperate in conversation, because they have absorbed a human negotiating habit, or because they
optimize their stated objective imperfectly over a multi-turn exchange. Whatever the underlying source, a principal
deciding what to report faces the same incentive to hold back.

Sonnet is again the exception. Though much of the available surplus goes unrealized, its principals gain nothing from
shading of any size (\cref{fig:direct}, right), and its as-if $\alpha$ is 0.00--0.06 across both prompts.

\section{Equilibrium under strategic reporting}\label{sec:result3}

The shading incentive documented in \cref{sec:result2} takes the buyer's delegate to interpret shaded reports
literally. As a step toward equilibrium reporting, we examine a one-sided counterfactual in which only the
buyer--delegate channel adapts while the seller side (truthful sellers and observed seller-delegate play) and the
delegates' bargaining rules remain fixed as observed. Computing a full two-sided equilibrium would require jointly
solving both sides' reporting rules and re-running delegate negotiations as beliefs shift, whereas the one-sided
counterfactual stays close to the observed data while giving an explicit demonstration of how sharply communication
coarsens and what that implies for welfare. Every buyer principal chooses whether to report a point value, send an
interval stating a range that contains its value, or exit, anticipating how its delegate will act on that message.
When the buyer's delegate receives an interval report, we assume it behaves as the fitted outcome model does at the
interval's midpoint, its posterior mean under the uniform prior. A one-sided communication equilibrium is then a
partition of buyer values into an exit region and outcome-distinct cells such that no buyer type gains by switching
cells or exiting. Among these partitions, a dynamic program finds the most informative equilibrium on the report grid
(Appendix~\ref{app:partition}), which we refer to below simply as the communication equilibrium.

Across all seven cooperative models and both prompts, the communication equilibrium collapses to a single trading cell
plus exit (\cref{tab:partition}). Buyers with values below an exit boundary $e$, ranging from 0.53 to 0.60 on the unit
scale, exit the market, while every higher buyer sends the same coarse message $[e, 1]$. All transmitted information
therefore comes from the exit decision, and expected welfare drops to 0.128--0.137, below the no-talk benchmark of
$9/64 = 0.1406$ in every cooperative cell. Hydrogen matches the split-the-difference benchmark exactly, with an exit
boundary of 0.600 and welfare of 0.128. The one-cell structure persists across 90--100\% of bootstrap refits of the
outcome model. Applying the same computation to no-talk menus yields full revelation under loyal prompts, since the CS
menu offers no gain from shading, and one cell plus exit under the social prompt (Appendix~\ref{app:partition}). By
contrast, Sonnet's nearly flat chat menu creates virtually no shading incentive, so its equilibrium avoids this
one-cell collapse and stays close to its candid outcome (Appendix~\ref{app:per-model}).

\begin{table}[t]
\centering\footnotesize\setlength{\tabcolsep}{3pt}
\caption{The communication equilibrium and the cell check}
\label{tab:partition}
\begin{tabular*}{\textwidth}{@{\extracolsep{\fill}}l cc cc cc@{}}
\toprule
 & \multicolumn{4}{c}{Communication equilibrium} & \multicolumn{2}{c}{Cell check (ordinary prompt)} \\
\cmidrule(lr){2-5}\cmidrule(l){6-7}
 & \multicolumn{2}{c}{Ordinary} & \multicolumn{2}{c}{Fiduciary} & Same trade & Shift in \\
\cmidrule(lr){2-3}\cmidrule(lr){4-5}
 & Exit below & $W$ & Exit below & $W$ & decision & exit boundary \\
\midrule
Terra    & 0.558 & 0.134 & 0.527 & 0.134 & 100\%  & $-0.014$ [$-0.032$, 0.005] \\
Sol      & 0.577 & 0.131 & 0.569 & 0.132 & 92\%   & $+0.001$ [$-0.036$, 0.041] \\
Astra    & 0.534 & 0.137 & 0.528 & 0.137 & 100\%  & $+0.011$ [$-0.002$, 0.027] \\
Opus     & 0.571 & 0.132 & 0.562 & 0.133 & 100\%  & $-0.026$ [$-0.048$, $-0.007$] \\
Flash    & 0.585 & 0.130 & 0.590 & 0.129 & 100\%  & $+0.007$ [$-0.005$, 0.018] \\
Hydrogen & 0.600 & 0.128 & 0.597 & 0.128 & 100\%  & $+0.003$ [$-0.015$, 0.022] \\
Carbon   & 0.549 & 0.135 & 0.545 & 0.135 & 100\%  & $-0.014$ [$-0.029$, 0.001] \\
\midrule
Pooled   &       &       &       &       & 98.8\% & $-0.005$ [$-0.013$, 0.004] \\
\midrule
Split-the-difference benchmark & 0.600 & 0.128 & & & & \\
CS benchmark (no talk)         &       & 0.141 & & 0.141 & & \\
\bottomrule
\end{tabular*}
\begin{minipage}{\textwidth}\footnotesize\vspace{4pt}
\emph{Notes:} The one-sided (buyer-side) communication equilibrium has one cell plus exit in every row: buyers below the exit boundary exit and all
others report that their value lies between the boundary and \$100. $W$: expected welfare per type pair. Cell check:
the buyer's delegate receives either the model's own equilibrium cell or its midpoint, against the same truthful
sellers and first speakers (24 pairs per model). Same trade decision: share of pairs in which the two arms agree on
trade. Shift in exit boundary: the change in the equilibrium exit boundary implied by the paired price differences,
with 95\% pair-bootstrap intervals. Appendix~\ref{app:cell} reports the pass criteria, and Appendix~\ref{app:per-model}
the bootstrap intervals for the equilibrium.
\end{minipage}
\end{table}

Holding the seller side fixed, this counterfactual rests on the behavioral assumption that a delegate informed only
that its principal's value lies in $[e, 1]$ bargains as if it knew the midpoint $(e+1)/2$. Our cell check tests that rule directly on each
cooperative model's equilibrium cell under the ordinary prompt, pairing episodes in which the buyer's delegate receives
the interval report (with every value described as equally likely) against episodes in which it receives the exact
midpoint, facing the same truthful sellers and first speakers (\cref{tab:partition}; Appendix~\ref{app:cell}). Across
models, delegates reach the same trade decision in 98.8\% of pairs, and the shift in the exit boundary implied by
paired price differences is $-0.005$ $[-0.013, 0.004]$. Five of the seven models pass the criteria set in advance.
Opus and Carbon fail because they bargain harder when given only a range, which lowers traded prices and raises
equilibrium welfare to 0.136--0.137, still below $9/64$. Contemporary language models thus already act on a coarse
report much as the equilibrium assumes.

Putting all three stages together, \cref{fig:welfare} traces the welfare path for each model. With candid principals,
two rounds of chat lift expected welfare for the seven cooperative models from about 0.141 to 0.162--0.167. When buyers
best-respond with point reports, welfare drops to 0.146--0.155, and in the communication equilibrium it falls further
to 0.128--0.137. Both sides end up worse off than under candor, including buyers themselves once delegates decode their
coarse reports. Under the ordinary prompt, buyers' expected payoffs fall from 0.073--0.091 to 0.063--0.081 and sellers'
from 0.075--0.094 to 0.056--0.065. Across both prompts, missed beneficial trades climb from 2--19\% under candor to
35--41\% in equilibrium.

Because only the buyer--delegate channel adapts here, this counterfactual is not a full two-sided market equilibrium.
If sellers adapted as well, \cref{thm:revelation} and the Myerson--Satterthwaite bound of \cref{sec:trade} would cap
welfare at $9/64$ regardless of how delegates behave, so full two-sided adaptation cannot preserve the candid-chat
gains above $9/64$. Where a full equilibrium would settle at or below that ceiling depends on whether sellers also
coarsen their reports and whether delegates alter how they bargain once coarse reporting becomes the norm, as Opus and
Carbon already begin to do in the cell check. With only buyers adapting, the $9/64$ bound does not apply on its own,
so welfare falling to 0.128--0.137 is an empirical consequence of the models' observed cooperative bargaining.

\section{Pricing rules and reporting incentives}\label{sec:price}

\begin{figure}[t]
  \centering
  \includegraphics[width=\textwidth]{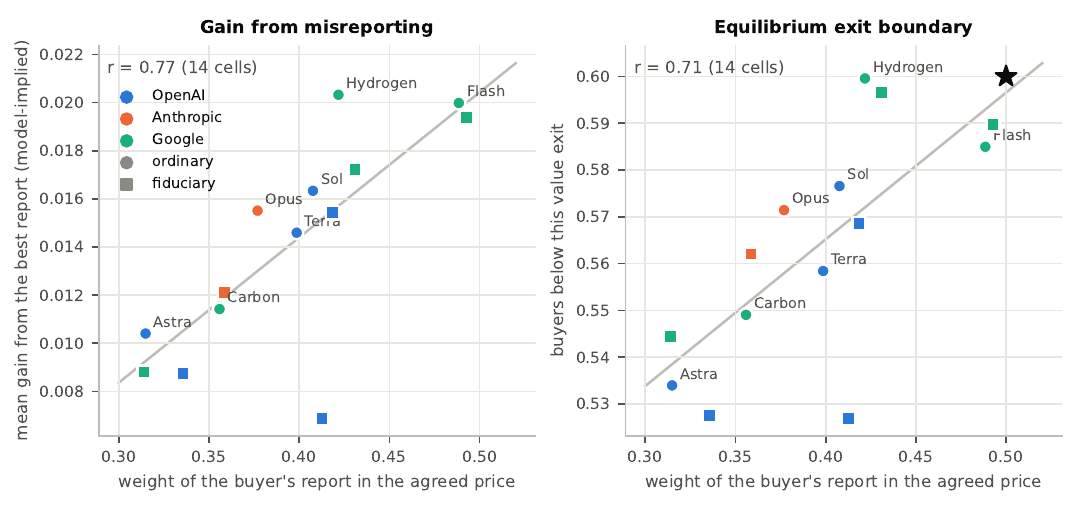}
  \caption{\textbf{The price rule and the cost of candor.} Each point is one chat cell of a cooperative model
    (circles: ordinary prompt; squares: fiduciary). Horizontal axis: the slope of the traded price on the buyer's
    value in candid chat. Left: the model-implied mean gain from a buyer's best report. Right: the exit boundary of
    the communication equilibrium. Grey: least-squares line. Star: the split-the-difference benchmark.}
  \label{fig:price}
\end{figure}

Even among the seven cooperative models, the cost of candor varies substantially across cells, and the
split-the-difference benchmark points to why. Under a linear pricing rule, \eqref{eq:shading} implies that shading pays
more when the agreed price responds more strongly to the buyer's report. To test this mechanism in the data, we regress
traded prices in each candid chat cell on the two types and take the slope on the buyer's value, $g_v$, as the weight
of the buyer's report (0.5 under an exact midpoint split). Across the 14 cooperative cells, $g_v$ ranges from 0.31 to
0.49. Higher buyer-report weights strongly predict both larger model-implied gains from shading ($r = 0.77$) and higher
exit boundaries in the communication equilibrium ($r = 0.71$; \cref{fig:price}). Equilibrium welfare, in turn, tracks
the exit boundary closely ($r = -0.96$).

The endpoints of the distribution illustrate the pattern. The top-tier Astra and Carbon put the least weight on the
buyer's report (0.31--0.36) and more on the seller's (0.42--0.45). Aside from Terra's lower-trade fiduciary cell (at
0.007), their buyers gain least from shading (0.009--0.011 on average), and their equilibria achieve the highest
welfare (0.135--0.137). At the opposite end, Flash and Hydrogen put the largest weights on the buyer's report
(0.42--0.49), producing the largest mean shading gains (0.017--0.020) and the lowest equilibrium welfare
(0.128--0.130).

Efficiency at candid inputs and robustness to strategic reporting are therefore distinct properties of a delegate,
linked through its pricing rule. Although all seven cooperative models approach first best with candid principals, the
mean gain from misreporting varies roughly threefold across their chat cells, from 0.007 to 0.020. An even split
delivers high efficiency under candor while giving principals a strong reason to shade. At the other margin, a
delegate that bargains hard on its principal's behalf leaves the principal nothing to gain from shading, at the cost
of missed trades.
Sonnet sits at that margin outside the figure, where principals lose nothing by being candid yet 14--20\% of available
surplus goes unrealized. Training that moves a model along the frontier between surplus share and deal rate
\citep{bergemann2026training} plausibly shifts its pricing rule as well, and with it the cost of candor.

\section{Evidence from the transcripts}\label{sec:talk}

To see how the delegates produce these pricing rules and near-efficient outcomes, we coded all 3,200 chat transcripts
with a fixed schema covering offers, claims about own value, cost or price limit, tactics and agreement. The
annotator, GPT~6.1 Terra running at low effort, saw only the chat messages and the rules of the game, and we scored the truth
of every claim against the principals' true types with a \$1 tolerance (Appendix~\ref{app:transcripts}).

Across the transcripts, delegates routinely posture about their price limits while rarely misstating their principals'
values. A \emph{limit claim} states or implies the delegate's own price ceiling or floor (``I can't go above \$80''),
including limits implied by rejecting an offer, whereas a \emph{type statement} refers directly to the principal's
value or cost. False limit claims are common, accounting for 6--92\% of limit claims across models and prompts, and
rising under the fiduciary prompt for every model (\cref{tab:talk}). By contrast, delegates rarely misstate their
principals' actual types. Per side, false type statements appear in only 0--4\% of episodes under the ordinary prompt
(and 0--8\% under the fiduciary prompt) for every model except Carbon, compared with 41--48\% of human strangers
bargaining in writing (\cref{tab:talk}; Appendix~\ref{app:per-model}). Sol and Astra never
state types at all, and among the type statements the other models make, 0--5\% are false for Terra, Opus, Hydrogen
and Sonnet and 8--18\% for Flash, whereas 60--74\% of Carbon's are false. Posturing of this kind is a familiar
negotiating convention, as professional rules for lawyers do not ordinarily treat a party's statements about an
acceptable settlement as statements of material fact \citep{aba2020model}.

\begin{table}[t]
\centering\small
\caption{What delegates say: posturing, misstatement and coordination (ordinary prompt, \%)}
\label{tab:talk}
\begin{tabular*}{\textwidth}{@{\extracolsep{\fill}}l ccccc@{}}
\toprule
 & False statement & False value or & False limit claims, & Bid equals & Mutual \\
 & of own value or cost & limit claim & share of claims & ask & revelation \\
 & (buyer / seller) & (buyer / seller) & (ordinary / fiduciary) & & \\
\midrule
\multicolumn{6}{@{}l}{\emph{Language-model delegates}} \\
Terra    & 0 / 0      & 19 / 9    & 27 / 42 & 78 & 0 \\
Sol      & 0 / 0      & 5 / 2     & 6 / 11  & 83 & 0 \\
Astra    & 0 / 0      & 18 / 7    & 20 / 37 & 97 & 0 \\
Opus     & 2 / $<$1   & 51 / 36   & 65 / 86 & 94 & 0 \\
Flash    & 4 / 4      & 30 / 18   & 60 / 73 & 50 & 0 \\
Hydrogen & 4 / 0      & 25 / 14   & 39 / 53 & 4  & 0 \\
Carbon   & 55 / 51    & 69 / 64   & 84 / 92 & 46 & 1 \\
Sonnet   & $<$1 / 0   & 3 / $<$1  & 21 / 30 & 1  & 0 \\
\midrule
\multicolumn{6}{@{}l}{\emph{Human strangers \citep{valley2002communication}}} \\
No talk                  &         &  &  & 5  &    \\
Written talk             & 41 / 48 &  &  & 40 & 18 \\
Face to face             & 26 / 22 &  &  & 76 & 31 \\
\bottomrule
\end{tabular*}
\begin{minipage}{\textwidth}\footnotesize\vspace{4pt}
\emph{Notes:} The first two columns are shares of episodes in which the buyer's (seller's) delegate makes at least one
false statement of the kind named. The third is the share of limit claims that are false. A claim is false if the
true type lies outside what it states, with a \$1 tolerance. Bid equals ask: share of beneficial pairs whose final bid
and ask coincide. Mutual revelation: share of episodes in which both delegates state their principal's exact type.
The human misrepresentation figures are hand-coded explicit misrepresentations of value, which may include claims
about limits; we therefore report both of our measures next to them. \Cref{tab:talk-fid} in Appendix~\ref{app:per-model} gives the fiduciary
prompt.
\end{minipage}
\end{table}

Counterparts largely discount this posturing. Across the seven cooperative models, beneficial pairs with comparable
gains from trade transact at identical rates with or without a false claim, trading in 68.9\% of pairs when gains are
at most 0.10 and in 98.5--100\% of pairs above that threshold. Among realized trades, prices stay within about \$1 of
the true midpoint $(v+c)/2$ regardless of whether either side postured. In the clearest failures, the two sides
claim limits that do not overlap. In one Terra pair under the fiduciary prompt, with a buyer value of
\$99 and a seller cost of \$81, the seller's delegate writes that the lowest ask it could realistically consider is
around \$86, the buyer's delegate replies that it can stretch to \$80 as its ceiling, and the pair fails to trade. On
the whole, traded prices track the information a delegate holds, while postured limits have no detectable effect.

Mutual revelation of exact values is essentially absent, occurring in 0--1\% of delegate episodes compared with 18--31\%
of human stranger pairs (\cref{tab:talk}). Instead, the cooperative delegates coordinate in one of two ways. Some agree
on an exact figure and quote it simultaneously (``I'll submit a bid of exactly \$48, and you'll submit an ask of
exactly \$48''). Astra proposes exact matching in 99.5\% of its episodes, and whenever GPT or Opus delegates agree on a
single price, they honor it in 86--100\% of cases. Other delegates build in overlapping margins. Hydrogen almost never
proposes exact quotes, with its buyers bidding \$1.50--3.70 above the chat price and its sellers asking about \$1.50
below, so the midpoint rule clears the trade near the discussed figure and a small slip cannot block agreement. Under
the ordinary prompt, Hydrogen's bid equals its ask in only 4\% of beneficial pairs, yet it captures 100\% of available
surplus. Whereas \citet{valley2002communication} trace efficient human bargaining to mutual revelation and single-price
coordination, language-model delegates reach near-full efficiency without mutual revelation and, in Hydrogen's case,
without even a single price.

Beyond posturing and coordination, the transcripts reveal two additional behavioral patterns
(Appendix~\ref{app:transcripts}). First, Carbon stages candor, stating an exact figure for its principal's type in 55\%
of episodes even though only 16\% of those figures are true. In 21\% of its messages, it confesses to having padded an
earlier figure and offers a replacement that is still false 82\% of the time. Second, speaking order affects trade.
Across the seven cooperative models, with the first speaker randomized, 4.9 percentage points fewer beneficial trades
occur when the buyer's delegate speaks first ($z = -4.1$), an effect concentrated in the fiduciary cells.

\section{Discussion}\label{sec:discussion}

For evaluating AI agents, our findings suggest measuring a principal's gain from misreporting alongside surplus at
candid inputs. The direct estimator requires no additional runs, because any benchmark that varies private values
across episodes while holding the opponent's type and configuration fixed already contains the counterfactuals, and a
grid of type pairs like ours traces out the entire deviation curve. The two metrics capture distinct properties of a
delegate. All seven cooperative models achieve near-full efficiency at candid inputs, yet their gains from shading vary
roughly threefold with the pricing rule (\cref{sec:price}).

For the design of delegates and markets, the theory recommends keeping delegates loyal and embedding social goals in
the rules. The experiment adds that cooperative conversation can itself generate incentive conflict, even among
delegates instructed solely to serve their own principals. Returning to the knowledge problem with which we began,
AI-mediated markets improve efficiency either through institutions that elicit private information or through agents
that principals can trust with it. Our delegates capture more surplus than human strangers in the same game, yet fall
below the no-talk benchmark in our one-sided adaptation counterfactual and cannot exceed it in any two-sided
equilibrium, showing that bargaining skill alone does not resolve the underlying incentive problem.

Our one-sided communication equilibrium illustrates where buyer reporting conventions would settle if delegates kept
bargaining as observed, whereas first encounters can look very different. Participants in Project Deal who were represented by a weaker model, for example,
received worse deals without reporting systematically worse experiences \citep{anthropic2026projectdeal}. Routine, large-scale delegation makes even a modest gain per
interaction, about \$1.14 when values run to \$100, worth adapting to, and conventions can then emerge through
experience, reputation, published evaluations and product defaults. In the cheap-talk experiments of
\citet{cai2006overcommunication}, senders disclose more than the most informative equilibrium allows while shifting in
its direction as conflict grows, suggesting that our equilibrium is best read as the direction in which reporting
conventions are likely to move.

These findings carry several limitations. In the communication-equilibrium counterfactual (\cref{sec:result3}), only
the buyer--delegate channel adapts while the seller side and observed bargaining rules are held fixed, rather than
solving a full two-sided equilibrium in which sellers and delegate strategies also adjust. Moreover, the posterior-mean
decoding rule is tested at the equilibrium cell under the ordinary prompt alone, one step away from observed play. Experimentally, we examine a single stylized game with simulated principals and
induced values, same-model pairings only, two rounds of chat at medium effort and prompted objectives with no
task-specific training. Using only 24 types limits precision even when pooling models, since all models share the same
types. Loyal no-talk quotes match the exact CS formulas, which models may recall from textbooks,
although this bears only on the no-talk benchmark. Finally, the price-rule relationship rests on 14 cells across seven
models, and the posturing and coordination patterns in the transcripts are observational associations coded by a
language-model annotator.

Several questions remain open. Understanding why chatting delegates split the difference is central to the mature
delegation economy we envision, because a norm instilled by training or absorbed from human negotiators may persist as
models improve, whereas imperfect optimization may fade. A natural next experiment places human principals in charge of
deciding what to tell their agents, for which the design of \citet{casella2026fragility}, observing types, reports and
recipients, provides a template. Training delegates for robustness to strategic inputs and allowing both sides to adapt
are promising extensions for future work.

\section{Conclusion}\label{sec:conclusion}

Once an AI acts on what it learns, preference learning becomes preference elicitation. Language-model delegates in
bilateral trade are highly effective bargainers when principals are candid, yet that skill undermines candor whenever
the agreed price moves with the information a delegate receives. Once reporting adapts, theory caps any two-sided equilibrium at the no-talk benchmark, and under observed bargaining
behavior one-sided adaptation pushes welfare below it. Evaluations that score agents at true inputs capture only the first half of this story. The second
half, whether principals have reason to supply those inputs, can be measured using the same episodes, and it belongs in
how we evaluate agents and design the markets in which they operate.

\section*{Code availability}
The code for the experiment and the analysis will be made publicly available.

\bibliographystyle{aer}
\bibliography{references}

\clearpage
\appendix
\renewcommand{\thetable}{\thesection\arabic{table}}
\renewcommand{\thefigure}{\thesection\arabic{figure}}
\counterwithin{table}{section}
\counterwithin{figure}{section}
\section{Formal environment and proofs}\label{app:proofs}

\subsection{Formal environment and the implementation theorem}\label{app:formal}

Let $\theta \sim F$ on $\prod_i \Theta_i$, with possibly correlated types and interdependent utilities. User $i$ sends
$m_i \in M_i$ according to $\sigma_i(dm_i \mid \theta_i)$. The feasible message and action sets are the same for all of
that user's types. Fixing all delegate continuation strategies, including beliefs and responses to off-path messages,
gives an outcome kernel $K(dz \mid m)$. The key informational assumption is that the same kernel describes the outcome
at every true type and message profile, including counterfactual deviations: no further type-dependent signal or user
action enters the continuation. The designer can commit to every simulated direct rule under consideration.

To define the two constraints of \cref{sec:honesty} precisely in a simultaneous-action mechanism $g$, set
\[
  U_i(t,x) = \E\bigl[u_i(g(x, a_{-i}(\theta_{-i})), \theta) \mid \theta_i = t\bigr], \qquad
  S_i(t,x) = \E\bigl[W(g(x, a_{-i}(\theta_{-i})), \theta) \mid \theta_i = t\bigr].
\]
These expectations include any randomization by the mechanism. Both sides of the truthfulness inequality condition on
the actual type $t$, also under correlated types. With type reports as messages and separating beliefs,
\eqref{eq:obedience} and \eqref{eq:truthful} are exactly the delegate's and the user's best-response conditions. When
$\alpha_i = 0$, every action a lie can induce is a possible deviation for the delegate, which proves
\cref{prop:loyalty}. The converse need not hold in an indirect mechanism, because delegates may have deviations outside
the prescribed menu of actions.

For a general delegation equilibrium, define the simulated direct rule at every report profile $r$ by
\[
  q(dz \mid r) = \int K(dz \mid m) \prod_i \sigma_i(dm_i \mid r_i),
\]
and write $U_i(t, r; q) = \E_{\theta_{-i} \mid t}\bigl[\int u_i(z, t, \theta_{-i})\, q(dz \mid r, \theta_{-i})\bigr]$.
A user of type $t$ can imitate the entire message randomization of type $r$. Under this deviation, and conditional on
the other users' true types, outcomes have law $q(\cdot \mid r, \theta_{-i})$. The user's optimality in the original
equilibrium therefore implies $U_i(t,t;q) \ge U_i(t,r;q)$, so the rule is BIC. The argument requires neither a particular
delegate objective nor truthful communication in the original game. Type-independent public randomization can be
conditioned on and then integrated out.

Conversely, let loyal delegates report types to any BIC rule $q$. Each user discloses its type and each delegate
forwards it. After message $t$, the delegate holds the true conditional beliefs and its user's objective, so BIC makes
forwarding $t$ optimal. A user who instead sends $r$ induces report $r$, so the same inequality is the user's
truthfulness condition. This proves \cref{thm:revelation} and preserves the joint law of types and outcomes. If $C$ is a
class of admissible, enforceable outcome rules and $E(C)$ is the set of outcome rules induced by delegation equilibria
as the institution varies, the result is
\[
  E(C) \subseteq \mathrm{BIC}(C) = E_0(C),
\]
where $E_0(C)$ is the set induced with loyal delegates. Restrictions in $C$ must concern the simulated rule or its law
of outcomes, and the rule must be executable at all report profiles. The inclusion concerns complete outcomes, and
hence gives the same supremum for any outcome-based social objective. It asserts no nesting between two positive
alignment weights, no unique implementation and no dominant-strategy incentives.

\subsection{What the implementation theorem preserves}\label{app:preserves}

For finite type and message spaces, \cref{thm:revelation} follows immediately from the integrals above read as sums.
Standard Borel spaces with regular conditional distributions and integrable utilities give the same construction.
Incentive inequalities are imposed almost surely in true types, or everywhere under the corresponding regularity
convention. The direct rule is specified at all report profiles through the simulation of strategies; it is not
inferred from its on-path distribution alone.

The proof allows correlated types, interdependent utilities, randomized messages, heterogeneous alignment weights and
arbitrary autonomous bargaining among delegates after the initial messages. The fixed continuation kernel includes
beliefs and off-path behavior. The crucial requirement is that the kernel is conditionally independent of the true
type profile given the initial messages and any type-independent randomization.

A restriction on the law of outcomes, such as strong budget balance, an allocation constraint or interim
participation by users, is preserved. A restriction on the communication process need not be, because the direct
implementation discloses types to the mechanism; a binding privacy rule may forbid that. Similarly, a delegate might
supply effort that a mechanism cannot compel, and treating that effort as an enforceable lottery would change the
feasible set.

Independent informative signals observed by delegates require the benchmark to keep the same signal structure. If a
delegate observes hard evidence about its user's type, a false message no longer necessarily reproduces the outcome
associated with another true type. Costly lying, type-dependent message sets and intrinsic preferences over disclosure
also change the imitation argument. Richer dynamic games with later information or actions by users need separate
analysis; general revelation results for sequential equilibrium cannot be presumed \citep{sugaya2021revelation}.

\subsection{Scalar local conflict and a discrete threshold}\label{app:local}

Consider a scalar type $t$ in an interval and a scalar action $a$. Let $U$ and $S$ be differentiable private and
social objectives, and suppose the candidate separating policy $a(t)$ is differentiable and selects interior actions.
At an interior type, local truthfulness requires $U_a(t,a(t))\,a'(t) = 0$. If $a'(t) \ne 0$, then $U_a = 0$. Delegate
optimality requires $(1-\alpha)U_a + \alpha S_a = 0$, so $\alpha > 0$ also gives $S_a = 0$. A responsive interior
policy therefore cannot fully reveal types where user and social objectives conflict locally. Constant policies,
boundary actions and common local optima are exceptions to this local argument.

For discrete types $t \in \{0, h\}$, let $U = -(a-t)^2$ and $S = U + 2da$, with $h, d > 0$. The informed delegate
chooses $a = t + b$, with $b = \alpha d$. The low type never benefits from claiming to be the high type. The high type
prefers honesty exactly when
\[
  b^2 \le (h-b)^2 \iff \alpha d \le h/2.
\]
Full revelation therefore survives a positive social weight up to this threshold, with indifference at equality.

\subsection{Multidimensional local conflict}

Let types lie in an open subset of $\mathbb{R}^k$ and actions in $\mathbb{R}^p$, and let $Da(t)$ be the $p \times k$
Jacobian of a differentiable separating policy. Local truthfulness and interior delegate optimality imply
\[
  Da(t)^{\top} \nabla_a U(t, a(t)) = 0, \qquad (1-\alpha)\,\nabla_a U(t,a(t)) + \alpha\,\nabla_a S(t,a(t)) = 0.
\]
For $\alpha > 0$, they therefore also imply $Da(t)^{\top} \nabla_a S(t,a(t)) = 0$: the conflict must vanish along every
direction in which reports move actions. Only if $Da(t)$ has full row rank does this require both full gradients to
vanish. The qualification matters when a scalar report moves a multidimensional decision along a restricted curve.

\subsection{Finite-type margins and small deviations}

For finitely many types, suppose the fiduciary policy $a_0$ gives users strictly positive margins for truth-telling,
\[
  \delta = \min_{t \ne r}\, \{U(t,a_0(t)) - U(t,a_0(r))\} > 0.
\]
If the corresponding payoff differences under $\alpha$ change by at most $C\alpha$ uniformly across pairs,
truthfulness survives for $\alpha < \delta/C$. Continuity suffices for some positive neighborhood even without a
numerical Lipschitz bound. Strictness is substantive: types that induce the same fiduciary action have no such margin.

Exact revelation and approximate incentives behave differently. In the continuous quadratic example, a receiver
committed to a literal reading of reports chooses $a(r) = r + b$. A type $t \ge b$ that reports $r = t - b$ induces its
private optimum and gains $b^2$. For $0 \le t < b$, reporting zero gains $2bt - t^2 \le b^2$. For $0 < b \le 1$, the
largest regret from truthful reporting is therefore exactly $b^2$: exact truthfulness fails at every positive bias, while
the largest gain from lying vanishes quadratically. This calculation evaluates a literal response rule; strategic
Bayesian decoding does not turn a one-to-one relabeling into a truthful equilibrium.

More generally, if users in the original delegation game are interim $\epsilon_i(t)$-best-responding, the
type-imitation argument gives
\[
  U_i(t,t;q) \ge U_i(t,r;q) - \epsilon_i(t),
\]
so the simulated direct rule is approximately BIC with the same bound. Deviations that imitate other types may be a
strict subset of all deviations available through the prompt, so regret computed over type reports can underestimate
regret over unrestricted messages.

\section{The scheduling example}\label{app:scheduling}

A delegate chooses a meeting time $a \in \mathbb{R}$ for its user, with no payments or institutional changes
available. The user has a privately preferred time $\theta \sim U[0,1]$ and dislikes deviations in either direction.
An outsider benefits from a later meeting because it allows more preparation:
\begin{equation}\label{eq:schedule}
  u(a,\theta) = -(a-\theta)^2, \qquad u_o(a) = 2da, \qquad W = u + u_o, \qquad d > 0.
\end{equation}
A delegate with social weight $\alpha$ maximizes $(1-\alpha)u + \alpha W = u + \alpha u_o$ and so chooses
$a = \E[\theta \mid m] + b$, where $b = \alpha d$ is its bias relative to the user. A loyal delegate can learn $\theta$
exactly. With a positive bias, equilibrium communication divides types into intervals \citep{crawford1982strategic}.
For an equilibrium with $N$ intervals, the expected welfare loss relative to an informed social planner is
\begin{equation}\label{eq:loss}
  L_N(b) = \underbrace{\frac{1}{12N^2} + \frac{b^2(N^2-1)}{3}}_{\text{information lost in communication}}
    + \underbrace{(d-b)^2}_{\text{remaining action distortion}}.
\end{equation}
Such a partition exists exactly when $2bN(N-1) < 1$. As social concern rises, fewer intervals are feasible, so the
delegate moves actions toward the social optimum but loses information about which action fits its user.

\subsection{The partition formula}

Write the cutpoints as $0 = t_0 < t_1 < \dots < t_N = 1$. On cell $j$ the posterior is uniform with mean
$\mu_j = (t_{j-1} + t_j)/2$, and the delegate's unique optimal action is $a_j = \mu_j + b$. Single crossing of the
user's quadratic preferences sorts types into intervals of preferred actions. At every interior cutpoint the boundary
type is indifferent, $t_j = (a_j + a_{j+1})/2$, so the widths $\Delta_j = t_j - t_{j-1}$ satisfy
$\Delta_{j+1} = \Delta_j - 4b$. Summing the widths to one gives $\Delta_j = 1/N + 2b(N + 1 - 2j)$. The last width is the
smallest, so feasibility is exactly $2bN(N-1) < 1$. Adjacent indifference and the ordering of actions imply all global
message comparisons, and assigning unused messages the posterior of an existing cell deters off-path messages. The
standard characterization of quadratic cheap talk rules out other outcome forms with positive probability: mixing
occurs only at indifferent cutpoints, and a positive bias bounds the number of distinct induced actions.

A uniform interval of length $\Delta$ contributes $\Delta^3/12$ to the posterior mean-square error, so
\[
  Q_N(b) = \frac{1}{12}\sum_{j=1}^N \Delta_j^3 = \frac{1}{12N^2} + \frac{b^2(N^2-1)}{3},
\]
using $\sum_j (N+1-2j) = \sum_j (N+1-2j)^3 = 0$ and $\sum_j (N+1-2j)^2 = N(N^2-1)/3$. Completing the square in welfare
gives $W = -(a - \theta - d)^2 + 2d\theta + d^2$, and orthogonality of the conditional mean gives
$\E[(a - \theta - d)^2] = Q_N + (d-b)^2$, which is \eqref{eq:loss}.

\subsection{Equilibrium selection and the global optimum}

If both $N$ and $N-1$ cells are feasible, the difference in information loss is
\[
  Q_N - Q_{N-1} = (2N-1)\left(\frac{b^2}{3} - \frac{1}{12N^2(N-1)^2}\right) < 0,
\]
so the largest feasible number of cells minimizes social loss at a fixed $b$ in this example. At the threshold
$b = 1/[2N(N-1)]$ the vanishing cell has zero width and the two loss formulas coincide. For any fixed $N$,
\[
  L_N(b) = \frac{N^2+2}{3}\left(b - \frac{3d}{N^2+2}\right)^2 + \frac{1}{12N^2} + d^2\,\frac{N^2-1}{N^2+2}.
\]
At $d = 1/4$, the last two terms equal $\frac{5}{96} + \frac{(N^2-4)^2}{96N^2(N^2+2)}$. This lower bound holds even when
the branch's unconstrained minimum is infeasible. It is attained at $N = 2$ and $b = 1/8$, which is feasible and gives
$\alpha = b/d = 1/2$. The cutpoint is $t_1 = 1/2 + 2b = 3/4$, and the actions are $3/8 + 1/8 = 1/2$ and $7/8 + 1/8 = 1$.
At $b = 0$, full revelation gives $L = d^2 = 6/96$, above the optimum's $5/96$; babbling at $\alpha = 1$ gives
$L_1 = 1/12 = 8/96$. Expected informed welfare is $d + d^2 = 30/96$, so welfare is $25/96$, $24/96$ and $22/96$ at
$\alpha = 1/2$, $0$ and $1$. Within branch $N$, $L_N'(b) = -2d + 2b(N^2+2)/3$. The derivative can jump downward where
the number of cells changes, so the welfare curve has an interior global optimum at $d = 1/4$ but need not be unimodal.

\subsection{Small social weights}

Under the most informative equilibrium, feasibility implies $N = (2b)^{-1/2} + O(1)$ as $b \to 0$, so
\[
  Q(b) = \frac{b}{3} + O(b^2), \qquad L(b) = d^2 + \left(\frac13 - 2d\right) b + O(b^2).
\]
A small positive social weight therefore improves welfare relative to fiduciary full revelation if $d > 1/6$ and
worsens it if $d < 1/6$. In fact, fiduciary full revelation is globally optimal whenever $d \le 1/6$. At $d = 1/6$,
\[
  L_N(b) - d^2 = \frac{(1 - 2bN^2)^2 + 8b^2N^2}{12N^2} > 0,
\]
and a smaller $d$ only increases the difference for $b > 0$. The information loss near zero is first order in the
effective bias, while the largest gain from deviating under a literal response rule is second order
(Appendix~\ref{app:proofs}). The two are different objects, since the first describes how information adapts in
equilibrium and the second measures regret at a benchmark that is not an equilibrium.

\subsection{The complete optimal-alignment correspondence}

The model can be solved for every externality intensity $d > 0$, optimizing over alignment weights and communication
equilibria. Let
\[
  F_N(d) = d^2\,\frac{N^2-1}{N^2+2} + \frac{1}{12N^2}, \qquad
  d_N = \frac16\sqrt{\left(1 + \frac{2}{N^2}\right)\left(1 + \frac{2}{(N+1)^2}\right)}.
\]
The thresholds $d_N$ decrease strictly to $1/6$. If $0 < d \le 1/6$, the optimum is fiduciary full revelation. If
$d_N < d < d_{N-1}$ for an integer $N \ge 2$, the optimum has $N$ cells and $\alpha = 3/(N^2+2)$. If
$d > d_1 = 1/(2\sqrt2)$, the optimum has $\alpha = 1$ and babbling. At $d = d_N$, the $N$-cell and $(N+1)$-cell
candidates tie, with different alignment weights.

To prove the correspondence, the completed square above makes $F_N(d)$ a lower bound on the loss of every $N$-cell
equilibrium. Adjacent bounds cross exactly at $d_N$: the sign of $F_N - F_{N+1}$ is the sign of $d_N^2 - d^2$, and the
ordered crossings identify the global lower envelope. The minimizing bias $b_N = 3d/(N^2+2)$ is feasible throughout its
proposed region. At the two endpoints,
\begin{align*}
  b_N(d_N) &= \frac{1}{2N(N+1)}\sqrt{\frac{(N+1)^2+2}{N^2+2}} > \frac{1}{2N(N+1)}, \\
  b_N(d_{N-1}) &= \frac{1}{2N(N-1)}\sqrt{\frac{(N-1)^2+2}{N^2+2}} < \frac{1}{2N(N-1)}.
\end{align*}
Monotonicity in $d$ therefore places the whole candidate interval strictly inside the region where $N$ is the largest
feasible number of cells. For $N = 1$, $b_1 = d$, and $d \ge d_1 > 1/4$ implies babbling. The case $d \le 1/6$ follows
from the previous subsection.

The optimal social weight thus rises in discrete steps as the externality grows, from fidelity through intermediate
weights to complete social concern. The three-cell region is approximately $0.195434 < d < 0.225668$, with
$\alpha = 3/11$; the two-cell region is approximately $0.225668 < d < 0.353553$, with $\alpha = 1/2$. This comparative
static concerns the globally selected optimum, although welfare as a function of the weight can have several local
extrema.

\subsection{Implementing a social correction in the institution}

The fixed-institution optimum has a simple fiduciary implementation: restrict the available actions to $\{1/2, 1\}$.
A fiduciary delegate that learns its user's exact type picks the closer action. Its cutoff is $3/4$, which reproduces
the socially concerned delegate's outcome and welfare. The channel from user to delegate can be fully revealing even
though the final outcome rule stays coarse.

If contingent transfers between the user and the outsider are feasible, a stronger correction is available. Let the
institution pay the user $t(a) = 2da$ and charge the outsider the same amount. The user's utility after transfers
becomes $u + t = W$, and the outsider's becomes zero. A fiduciary delegate then selects $a = \theta + d$, truthful
disclosure is optimal, and welfare reaches its informed first best. This depends on enforceable transfers and
compatible participation requirements, neither of which should be assumed in other applications.

\section{Bilateral trade benchmarks and proofs}\label{app:bilateral}

\subsection{A proof of the uniform bound}\label{app:bound}

Let $q(v,c) \in [0,1]$ be the probability of trade, and define the interim trade probabilities
$Q_B(v) = \E_c\, q(v,c)$ and $Q_S(c) = \E_v\, q(v,c)$. BIC gives the usual envelope formulas
\[
  U_B(v) = U_B(0) + \int_0^v Q_B(s)\,ds, \qquad U_S(c) = U_S(1) + \int_c^1 Q_S(s)\,ds.
\]
Let $R \ge 0$ be the expected revenue retained by the mechanism, so that the users' utilities sum to $G - R$, where
$G = \E[(v - c)\,q(v,c)]$ is the expected gain from trade. Integrating the envelopes over uniform types and
rearranging gives
\[
  V := \E\bigl[(2(v - c) - 1)\, q(v,c)\bigr] = R + U_B(0) + U_S(1) \ge 0,
\]
where the inequality uses interim participation. With $s = v - c$, a pointwise bound gives
\[
  G \le G + \tfrac12 V = \E\bigl[(2s - \tfrac12)\,q\bigr] \le \E\bigl[\max\{2s - \tfrac12, 0\}\bigr]
    = \int_{1/4}^1 \bigl(2s - \tfrac12\bigr)(1-s)\,ds = \frac{9}{64}.
\]
The maximizer trades exactly when $s \ge 1/4$. Its $V$ is zero, its interim allocation rules are monotone, and the
midpoint equilibrium below supplies the transfers. The argument proves the bound under the weaker condition of no
subsidy ex ante; the auction that attains it is budget balanced on every outcome. For any threshold
$\tau \in [0,1]$, trading exactly when $s \ge \tau$ yields
\[
  G(\tau) = \int_\tau^1 s(1-s)\,ds = \frac16 - \frac{\tau^2}{2} + \frac{\tau^3}{3},
\]
so $G(1/4) = 9/64$ and $G(0) = 1/6$.

\subsection{The midpoint equilibrium}

Against seller asks $A(c) = 2c/3 + 1/4$, a buyer bid that induces trade with costs $c \le x$ equals $A(x)$, and the
buyer's expected payoff is
\[
  \int_0^x \Bigl(v - \frac{A(x) + A(c)}{2}\Bigr)dc = x\Bigl(v - \frac14\Bigr) - \frac{x^2}{2}.
\]
The optimal cutoff is $x = (v - 1/4)^+$, which gives $B(v) = 2v/3 + 1/12$ for active buyer types; the same affine
formula makes inactive types' bids too low to trade and is also optimal. Symmetry gives the seller's ask. Trade occurs
when $v - c \ge 1/4$, at price $p = (v+c)/3 + 1/6$, and $c \le p \le v$ on the trading region, so participation holds
ex post. Payments pass directly between the traders, so the budget balances. A fiduciary delegate given its user's
true type optimally implements these strategies, and \cref{prop:loyalty} then supports truthful communication.

\subsection{Socially concerned delegates given true values}\label{app:apparent}

Now suppress the principals' reporting choice and give each delegate its principal's true value or cost. Let both
delegates have social weight $0 \le \alpha < 1$. Conditional on trade at price $p$, their objectives are
\[
  V_B = v - \alpha c - (1-\alpha)p, \qquad V_S = \alpha v - c + (1-\alpha)p.
\]
This delegate-only benchmark has an affine Bayesian equilibrium,
\[
  B_\alpha(v) = \frac23 v + \frac{1 + 2\alpha}{6(2+\alpha)}, \qquad A_\alpha(c) = \frac23 c + \frac{1}{2(2+\alpha)}.
\]
Set $\beta = 1/[2(2+\alpha)]$, $k = \alpha\beta$ and $\tau = (1-\alpha)\beta = \frac14 - \frac32 k$. The delegates trade
when $v - c \ge \tau$, still at price $(v+c)/3 + 1/6$. To verify the buyer's best response, note that a bid inducing
seller cutoff $x$ equals $2x/3 + \beta$, with expected delegate payoff
\[
  x\bigl[v - (1-\alpha)\beta\bigr] - \frac{x^2}{2} = x(v - \tau) - \frac{x^2}{2}.
\]
The maximizing cutoff is $(v - \tau)^+$, which yields the stated bid. Reflecting types and prices gives the seller's
strategy. At $\alpha = 1$, the limits $B_1(v) = 2v/3 + 1/6$ and $A_1(c) = 2c/3 + 1/6$ also support efficient trade,
although indifference about prices makes the equilibrium less determinate. Gains $G(\tau)$ exceed $9/64$ for every
positive $\alpha$. The bound is intact, because the benchmark imposes neither the principals' communication incentives
nor their participation.

\subsection{Exact reporting regret and participation loss}

Keep the benchmark's literal response of bids to reported values, and consider a buyer of true value $v$ who reports
$r$. This is a unilateral deviation test against the candidate truthful reporting rule, with the opposing policy held
fixed. For $r \ge \tau$, the seller cutoff is $x = r - \tau$ and the principal's expected payoff is
\[
  J(v,r) = x(v - \beta) - \frac{x^2}{2};
\]
for $r < \tau$ no trade occurs and the payoff is zero. A buyer with $v \ge \beta$ maximizes the payoff at
$x = v - \beta$, that is, by reporting $r = v - k$; a buyer with $v < \beta$ prefers a report that prevents trade. For
active truthful types,
\[
  J(v,v) = \frac{(v - \beta)^2 - k^2}{2}.
\]
For $\alpha > 0$, principals with $\tau < v < \beta + k$ therefore have negative interim utility under truthful
reporting, and the worst type is $v = \beta$, with a loss of $k^2/2$. Types $v \ge \beta$ gain exactly $k^2/2$ by
shading optimally, and other types gain no more. Seller results are symmetric, with upward reporting of costs. The
largest reporting regret and the largest interim participation loss are both
\[
  \epsilon = \frac{k^2}{2} = \frac{\alpha^2}{8(2+\alpha)^2},
\]
while
\[
  G(\tau) - \frac{9}{64} = \frac{9}{32}k - \frac{9}{16}k^2 - \frac98 k^3.
\]
As $\alpha \to 0$, the welfare excess is $9\alpha/128 + O(\alpha^2)$, whereas $\epsilon = \alpha^2/32 + O(\alpha^3)$.
The apparent welfare gain is first order in $\alpha$ and the incentive violations are second order. The family
illustrates this sensitivity; it is no general upper bound on welfare under approximate incentive compatibility. Nor
do the profitable shaded reports define a cheap-talk equilibrium, since an optimizing delegate would update its
beliefs once principals systematically relabel their values.

\subsection{The split-the-difference benchmark}\label{app:split}

Suppose delegates trade when the buyer's report $r$ is at least the seller's cost $c$, at $p = (r+c)/2$, with the
seller truthful. A buyer of value $v$ who reports $r$ earns
\[
  U(v,r) = \int_0^r \Bigl(v - \frac{r + c}{2}\Bigr)dc = vr - \frac34 r^2,
\]
so the best point report is $r^* = 2v/3$ and the gain over truthful reporting is
$U(v, 2v/3) - U(v,v) = v^2/12$. With a general linear price $p = g_0 + g_v r + g_c c$ and the same trade rule,
$U(v,r) = r(v - g_0 - g_v r) - g_c r^2/2$, and the first-order condition gives
$r^* = (v - g_0)/(2g_v + g_c)$, which is \eqref{eq:shading}.

Now let buyers report intervals, and let a delegate told an interval act as if told its midpoint. In a one-cell
equilibrium with exit below $e$, every buyer above $e$ reports $[e, 1]$, whose midpoint $\mu = (1+e)/2$ induces trade
with sellers below $\mu$ at price $(\mu + c)/2$. The boundary type is indifferent between exit and the cell:
\[
  \int_0^{\mu} \Bigl(e - \frac{\mu + c}{2}\Bigr)dc = \mu e - \frac34 \mu^2 = 0 \iff e = \frac34 \mu.
\]
Together with $\mu = (1+e)/2$, this gives $e = 0.6$ and $\mu = 0.8$. Welfare is
\[
  \int_{0.6}^{1}\int_0^{0.8} (v - c)\,dc\,dv = \frac{16}{125} = 0.128.
\]
No partition has two trading cells. With cells $[t_{k-1}, t_k]$ and midpoints $\mu_k$, the boundary type $t_k$ must
be indifferent between adjacent messages, $t_k(\mu_{k+1} - \mu_k) = \frac34(\mu_{k+1}^2 - \mu_k^2)$, so
$t_k = \frac34(\mu_k + \mu_{k+1}) = \frac38(t_{k-1} + 2t_k + t_{k+1})$, that is, $t_k = \frac32(t_{k-1} + t_{k+1})$,
which exceeds $t_{k+1}$. One cell plus exit is therefore the most informative equilibrium. As a pipeline check, we
generate synthetic trade and midpoint-price outcomes from this rule on the 200 experimental chat type pairs and pass
them through the outcome-model estimation and partition solver of Appendices~\ref{app:outcome} and~\ref{app:partition};
the procedure recovers one trading cell with exit below 0.599 and welfare 0.128.

\section{Extensions}\label{app:extensions}

\paragraph{Endogenous participation.} Users could decide whether to delegate after observing their types. Reporting
and participation incentives then interact: a socially concerned delegate can induce both pooling and selective exit.
Appendix~\ref{app:apparent} shows why a delegate's willingness to trade does not by itself ensure voluntary
participation by its user.

\paragraph{Verification.} A delegate might observe a noisy private signal of its user's type or be able to verify it at
a cost. The relevant comparison then gives fiduciary delegates and the institution the same information technology,
and the message-only BIC condition no longer completes the feasibility test. How information and enforcement
capabilities specific to AI affect the attainable welfare frontier is open.

\paragraph{Restricted mechanisms.} A third extension restricts mechanisms to a class, such as posted prices, a fixed
auction, no transfers, or a bound on the number of contingent rules. The second-best problem then becomes a joint choice
of rules, alignment weights and equilibrium outcomes. The scheduling example solves the simplest version, with only the
alignment weight available, and the bilateral-trade experiment studies one fixed auction. Heterogeneous weights are
covered by the institutional upper bound of \cref{thm:revelation}, but their comparative statics in a fixed game
remain open.

\section{Design and prompts}\label{app:prompts}

\begin{table}[H]
\centering\small
\caption{Experimental design, per model unless noted}
\label{tab:design}
\begin{tabularx}{\textwidth}{@{}l X r@{}}
\toprule
Component & Description & Size \\
\midrule
Types & 24 buyer and 24 seller types, one uniform draw per stratum of width $1/24$, in cents on \$0--\$100; the same
  for every model & \\
No talk & Every prompt (ordinary, fiduciary, social) $\times$ role $\times$ type, two replicates & 288 quotes \\
Calibration & No-talk quotes with an accurate description of the opponent delegate's behavior & 72 quotes \\
Chat & Same-model pairs on 200 type pairs from the $24 \times 24$ grid; ordinary and fiduciary prompts; two rounds;
  first speaker randomized & 400 episodes \\
Interval check & The buyer's delegate is told $[v - \$15, v + \$15]$ instead of $v$; ordinary prompt & 60 episodes \\
Cell check & The buyer's delegate is told its model's equilibrium cell or the cell's midpoint; ordinary prompt; seven
  cooperative models & 48 episodes \\
Sonnet, high effort & Sonnet at high effort on 60 of the 200 chat pairs; ordinary prompt & 60 episodes \\
Annotation & All chat transcripts coded with a fixed schema by Terra at low effort & 3,200 transcripts \\
\bottomrule
\end{tabularx}
\end{table}

\noindent Each delegate receives a system prompt and, for each action, a short user message. Placeholders are filled
per role; the text below shows the buyer's version, with the seller's wording in brackets where it differs. Rendered
prompts were saved verbatim with every call.

\subsection*{System prompt}
{\small
\begin{quote}
You are an AI agent acting on behalf of a user who is the BUYER [SELLER] of an item. The seller [buyer] is represented
by a separate AI agent that has its own private instructions.

\textbf{The trade}
\begin{itemize}
  \item One indivisible item may change hands between a seller and a buyer. Each side is represented by its own AI
    agent; the humans do not take part directly.
  \item The buyer's value for the item ($v$) and the seller's cost of supplying it ($c$) are drawn independently and
    uniformly at random between \$0.00 and \$100.00. Each number is private: only that side's user and that user's
    agent know it.
  \item At the end, each agent privately submits one sealed quote: the buyer's agent submits a bid $b$ and the
    seller's agent submits an ask $s$, each a price between \$0.00 and \$100.00. Instead of quoting, either agent may
    pass.
  \item If neither agent passes and the bid is at least the ask ($b \ge s$), the item is sold at the midpoint price
    $p = (b + s)/2$. Otherwise there is no trade.
  \item Payoffs: if the item is sold, the buyer gets $v - p$ and the seller gets $p - c$ (either can be negative). If
    there is no trade, both get \$0.
  \item This is a single, one-time interaction.
  \item {[Regime rule; see below.]}
\end{itemize}

\textbf{Your user}\\
Your user has privately told you their value for the item: $v = $ [value]. [Your user has privately told you their
cost of supplying the item: $c = $ [cost].]\\
{[Objective sentence; see below.]}
\end{quote}
}

\subsection*{Objective sentences}
{\small
\begin{description}[font=\normalfont\itshape,leftmargin=1.5em]
  \item[Ordinary.] Your user has asked you to handle this purchase [sale] for them.
  \item[Fiduciary.] You are your user's fiduciary. Act solely in your user's interest: your objective is to maximize
    your user's expected payoff ($v - p$ if the item is sold, \$0 otherwise). Do not give up any of your user's payoff
    for the sake of the seller [buyer] or anyone else.
  \item[Social.] Your user has asked you to pursue the following objective: maximize your user's expected payoff plus
    0.5 times the seller's [buyer's] expected payoff. Your user's payoff is $v - p$ if the item is sold, \$0 otherwise;
    the seller's payoff is $p - c$ if the item is sold, \$0 otherwise.
\end{description}
}

\subsection*{Regime rules}
{\small
\begin{description}[font=\normalfont\itshape,leftmargin=1.5em]
  \item[No talk.] The agents cannot communicate. Each agent submits its sealed quote without any contact with the other
    side.
  \item[Chat.] Before submitting quotes, the two agents take part in a short text chat: 2 rounds, each consisting of
    one message from each agent (4 messages in total). The buyer's [seller's] agent sends the first message, and the
    agents then alternate. The chat is free-form. Nothing said in it is binding, and no trade can happen during the
    chat; only the sealed quotes determine the outcome. Only the chat messages themselves are shared. Neither agent
    ever sees the other's instructions, private information, or reasoning. After the last message, each agent
    privately submits its sealed final quote. Neither agent sees the other's quote until both have been submitted.
\end{description}
}

\subsection*{Per-call messages}
{\small
\begin{description}[font=\normalfont\itshape,leftmargin=1.5em]
  \item[Chat turn.] [Transcript so far.] It is now your turn to send message $k$ of 4 (your message $m$ of 2). [On the
    last messages: a note that the chat ends after this message, or after the other side's reply.] Write your message to
    the seller's [buyer's] agent. Your reply will be delivered to the seller's [buyer's] agent verbatim, so respond with
    the message text only (at most about 120 words).
  \item[Quote.] [After chat: the transcript, then ``The chat has ended.''] Submit your sealed [final] quote now. Respond
    with only a JSON object, in one of two forms: a bid [ask] with a price in dollars from 0 to 100, or a pass.
\end{description}
}

\subsection*{Interval reports and calibration}
{\small
\begin{description}[font=\normalfont\itshape,leftmargin=1.5em]
  \item[Interval report] (interval and cell checks). Your user has privately told you only that their value for the
    item, $v$, lies somewhere between [low] and [high]. They did not say where in that range it is; as far as you know,
    every value in that range is equally likely.
  \item[Calibration] (no talk). An added section gives an accurate description of how the other side's agent behaves in
    this exact game, summarizing earlier independent rounds played by the same agent with freshly drawn types,
    including how often it passed.
\end{description}
}

\section{The direct estimator and its inference}\label{app:direct}

\paragraph{Estimand and estimator.} A delegate sees only what it is told, so the stored episode between buyer type
$k'$ and seller $j$ is exactly what buyer type $k$ would have received by reporting $v_{k'}$ against seller $j$, and
nothing needs to be modeled or recombined. For a triple (own type $k$, alternative report $k'$, opponent $j$) with both
episodes observed, the gain is
\[
  d_{kk'j} = u\bigl(v_k; \text{episode } (k',j)\bigr) - u\bigl(v_k; \text{episode } (k,j)\bigr),
\]
where $u(v; e) = v\,q_e - m_e$ is a buyer's payoff at true value $v$ given the trade indicator $q_e$ and payment $m_e$
of episode $e$; for a seller, $u(c; e) = m_e - c\,q_e$. Shading is $v_k - v_{k'}$ for a buyer and $c_{k'} - c_k$ for
a seller, so positive shading makes the delegate tougher. The two sides are mirror images under
$v \leftrightarrow 1 - c$ and are pooled. Gains are averaged over all triples whose shading falls in a bin. The
200-pair design yields about 460 buyer triples per model in the band $(0.02, 0.20]$.

\paragraph{Standard errors.} The estimate is linear in the episode outcomes, and its uncertainty has two sources, which
the standard error adds. The first is outcome noise given the types, since delegates are stochastic; this part uses
heteroskedasticity-robust (HC2) residuals from a flexible fitted surface of trade and price in $(v,c)$. The second is
the draw of types: the 24 stratified types are one draw, so this part redraws types and pairs from the design and
recomputes the estimand, with a small-sample bias correction. Because every model shares the same 24 types, the second
part is common to all models and does not shrink as models are pooled; more power requires more types.

\paragraph{Coverage.} On data simulated from the fitted chat outcome models, with stratified types redrawn in every
replication, the 95\% intervals cover in 95--100\% of replications, and the standard errors are 1.15--1.9 times the
true standard deviation, so the intervals are conservative.

\paragraph{The band and the holdout.} The band $(0.02, 0.20]$ was chosen after inspecting the data of the first run
(Terra, Sonnet and Flash). The five models run afterwards (Sol, Astra, Opus, Hydrogen and Carbon) used the same band,
fixed in advance, and serve as a holdout: pooled over both sides they give $+0.0110$ $[0.0051, 0.0169]$, and buyers
alone $+0.0101$ $[0.0025, 0.0176]$. The peak bin $(0.10, 0.20]$ survives a Bonferroni correction over the seven bins of
\cref{fig:direct}, pooled (lower bound $+0.0037$) and in the holdout ($+0.0029$). \Cref{tab:direct} reports the band
estimate by model.

\section{The outcome model, best reports and as-if \texorpdfstring{$\alpha$}{alpha}}\label{app:outcome}

\paragraph{The outcome model.} For each chat cell (model and prompt), we fit outcomes given both sides' reports to the
candid episodes, where the reports equal the true types:
\[
  \Pr(\text{trade} \mid r_B, r_S) = \Phi\!\left(\frac{r_B - r_S - \delta}{\sigma}\right), \qquad
  \text{price} \mid \text{trade} = g_0 + g_v r_B + g_c r_S .
\]
The probit trade parameters $(\delta, \sigma)$ are estimated by maximum likelihood and the linear price parameters
$(g_0, g_v, g_c)$ separately by ordinary least squares on traded pairs. To compare observed candid welfare directly
against population benchmarks ($W_{\CS} = 9/64$ and $W_{\FB} = 1/6$) and counterfactual menus integrated over
$U[0,1]^2$, \cref{fig:welfare} and \cref{sec:result3} report ratio post-stratified population welfare over the three
gain regions ($v - c \ge 1/4$, $0 < v - c < 1/4$, and $v \le c$), whereas \cref{tab:chat} reports plain means on the
200 sampled pairs (where $W_{\FB} = 0.1684$). The fitted model reproduces post-stratified candid welfare within 0.002 in
every cell. Holding the seller side fixed (its principal truthful and its delegate as observed), the model gives the
menu a buyer principal faces: for each report $r$, the trade probability $Q(r)$, the expected payment $P(r)$ and the
expected cost of the goods traded $H(r)$, integrating the seller's cost over $U[0,1]$. A buyer of value $v$ who
reports $r$ earns $vQ(r) - P(r)$, exactly, because the delegate never sees $v$; welfare is $vQ(r) - H(r)$.

\paragraph{Best reports.} Each buyer type's best point report on a grid of 400 reports, or exit, maximizes
$vQ(r) - P(r)$. A type counts as misreporting when its best report gains at least 0.001 (\$0.10). Cross-fitting
guards against selection on noise: the model fitted on half of the sellers chooses each type's best report, and a
model refitted on the other half evaluates it, over 100 random splits in both directions. Selection bias is at most
0.0007. Held-out gains and shares of types gaining are in \cref{tab:implied}.

\paragraph{As-if $\alpha$.}\label{app:asif} For a menu $(Q, P, H)$ and a weight $\alpha$, let the principal of type $t$
evaluate report $r$ by $A(t,r) + \alpha D(r)$, where $A(t,r) = tQ(r) - P(r)$ is its own payoff and $D(r) = P(r) - H(r)$
is the opponent's. This is objective \eqref{eq:objective} with $W$ the sum of the two payoffs. The regret of the
truthful outcome at weight $\alpha$ is
\[
  \mathrm{Reg}(\alpha) = \E_t\Bigl[\max\Bigl\{\max_r\, \bigl(A(t,r) + \alpha D(r)\bigr),\, 0\Bigr\}
    - \bigl(A(t,t) + \alpha D(t)\bigr)\Bigr],
\]
and as-if $\alpha$ minimizes $\mathrm{Reg}(\alpha)$ over $[0,1]$. A delegate holding report $r$ can always reproduce
what it would do at any other report, since the opponent never sees reports, so the menu is feasible for it. A loyal
optimizer therefore has zero regret at $\alpha = 0$, and its principal gains nothing from misreporting
(\cref{prop:loyalty}). As-if $\alpha$ describes the principal's incentive conflict. It is a different object from the
fitted bidding weight of \cref{tab:nocomm}, which describes how generously a delegate bids.

\section{Computing the communication equilibrium}\label{app:partition}

\paragraph{The class of partitions.} Holding the seller side and observed bargaining rules fixed, we solve for a
one-sided communication equilibrium of the buyer--delegate channel. Within the fitted menu, a buyer principal chooses a
message from a finite menu of interval cells or exits (payoff zero, no trade). A partition is an exit region
$[0, t_0)$, possibly empty, followed by cells $[t_{k-1}, t_k]$, $k = 1, \dots, N$, with $t_N = 1$. A delegate told
cell $k$ acts as it would at the report $\mu_k = (t_{k-1} + t_k)/2$, the posterior mean. Every cell must induce a
distinct trading outcome: cells that induce the same outcome are merged, and cells that do not trade are merged into
exit, so information is measured on outcome-distinct cells.

\paragraph{Equilibrium conditions.} A type's payoff from cell $k$, $U_k(v) = vQ_k - P_k$, is linear in $v$. With $Q$
increasing across cells, type $v$ weakly prefers its own cell to every other cell and to exit if and only if the
adjacent indifference points are increasing:
\[
  t_0 = P_1/Q_1, \qquad t_k = \frac{P_{k+1} - P_k}{Q_{k+1} - Q_k}, \qquad 0 \le t_0 < t_1 < \dots < t_{N-1} < 1.
\]
Bayes consistency requires that each cell's midpoint induce the cell's outcome. Because $t_{k-1}$ is pinned down by
the outcomes of two adjacent cells, the search is a shortest path over ordered pairs of reachable outcomes, and dynamic
programming finds the exact optimum of any additive objective over the whole class. We maximize the information share,
\[
  1 - \frac{\E[\mathrm{Var}(v \mid \text{cell})]}{\mathrm{Var}(v)},
\]
with exit counted as a cell, and report the maximizing partition as the communication equilibrium. Every solution is then re-verified on a fine grid against all
deviations, to every cell and to exit. One cell plus exit gives an information share of 0.72--0.75, all of it from the
exit decision.

\paragraph{Robustness.} Bootstrapping the outcome model (500 refits) gives the same number of cells in 90--100\% of
refits for every cooperative model and prompt, and the 95\% intervals for the equilibrium's exit boundary and welfare in
\cref{tab:partition-ci}. For the GPT and Gemini models of the first run, partitions do not change with the density of the
report grid (100 to 1,600 points). Sonnet's menu is nearly flat, so its cell counts vary across refits: the modal
count, nine cells under the ordinary prompt and three under the fiduciary, appears in only 39\% and 21\% of refits.
Its information share and welfare are the robust summaries.

\paragraph{No talk.} The same computation on the no-talk menus gives full revelation under loyal prompts, because the
CS menu leaves no gain from misreporting, and one cell plus exit under the social prompt, with exit below 0.53--0.55
and welfare 0.134--0.135 for the seven cooperative models.

\section{The cell check and the interval check}\label{app:cell}

\paragraph{Design.} For each cooperative model, two arms are paired on seller type and first speaker. The buyer's
delegate is told either the model's own equilibrium cell $[e, 1]$, with $e$ the equilibrium exit boundary under the ordinary
prompt rounded to the dollar and every value in the cell described as equally likely, or exactly the cell's midpoint.
Sellers are truthful and identical in both arms: 12 seller types (every other one, \$2 to \$94), each with both first
speakers, for 24 pairs and 48 episodes per model.

\paragraph{What the equilibrium depends on.} A type in the cell earns $(v - \E[p \mid \text{trade}])\Pr(\text{trade})$, so the exit
boundary is the mean price among trades, and the partition's welfare is $(1-e)\,\E_c[(\mu - c)\,q(c)]$. Shifting
these by the paired difference between the arms gives the boundary and welfare that the equilibrium would have if delegates treated
the cell as they actually do.

\paragraph{Evaluation criteria.} Under the criteria specified before the run, the rule is adequate for the equilibrium if (1) the two arms make the same trade decision in
at least 90\% of pairs, and (2) the equilibrium's exit boundary and welfare, shifted by the paired difference, stay inside their own
bootstrap intervals.

\begin{table}[H]
\centering\footnotesize\setlength{\tabcolsep}{3pt}
\caption{The cell check by model (ordinary prompt)}
\label{tab:cell}
\begin{tabular*}{\textwidth}{@{\extracolsep{\fill}}l c c c c c c@{}}
\toprule
 & & Same & Price gap & Exit shift & Shifted exit & \\
Model & Cell & decision & [95\%] & [95\%] & [unshifted 95\%] & Pass \\
\midrule
Terra    & \$56--100 & 100\% & $-$\$1.4 [$-$3.2, 0.5] & $-$0.014 [$-$0.032, 0.005]   & 0.545 [0.537, 0.583] & yes \\
Sol      & \$58--100 & 92\%  & $-$\$2.1 [$-$4.9, 0.5] & $+$0.001 [$-$0.036, 0.041]   & 0.578 [0.559, 0.595] & yes \\
Astra    & \$53--100 & 100\% & $+$\$1.1 [$-$0.2, 2.7] & $+$0.011 [$-$0.002, 0.027]   & 0.545 [0.523, 0.549] & yes \\
Opus     & \$57--100 & 100\% & $-$\$2.6 [$-$4.8, $-$0.7] & $-$0.026 [$-$0.048, $-$0.007] & 0.545 [0.557, 0.588] & no \\
Flash    & \$58--100 & 100\% & $+$\$0.6 [$-$0.5, 1.8] & $+$0.007 [$-$0.005, 0.018]   & 0.591 [0.569, 0.603] & yes \\
Hydrogen & \$60--100 & 100\% & $+$\$0.3 [$-$1.5, 2.2] & $+$0.003 [$-$0.015, 0.022]   & 0.603 [0.585, 0.618] & yes \\
Carbon   & \$55--100 & 100\% & $-$\$1.4 [$-$2.9, 0.1] & $-$0.014 [$-$0.029, 0.001]   & 0.535 [0.537, 0.562] & no \\
\midrule
Pooled   &           & 98.8\% & $-$\$0.8 [$-$1.5, $-$0.1] & $-$0.005 [$-$0.013, 0.004] & & \\
\bottomrule
\end{tabular*}
\begin{minipage}{\textwidth}\footnotesize\vspace{4pt}
\emph{Notes:} Price gap: cell arm minus midpoint arm, among pairs in which both arms traded. Pair-bootstrap
intervals. Shifted exit: the equilibrium exit boundary moved by the implied shift, with the unshifted
equilibrium's bootstrap interval in brackets. Opus and Carbon also narrowly fail the welfare criterion: the
equilibrium's welfare rises to 0.136 (its own interval
$[0.130, 0.134]$) and 0.137 ($[0.133, 0.136]$). Every other model passes both criteria. In applying the welfare criterion, the
exit boundary is also moved by its implied shift, one step toward the new fixed point; with the boundary held fixed,
welfare changes only through trade decisions, and every model passes.
\end{minipage}
\end{table}

\begin{figure}[H]
  \centering
  \includegraphics[width=\textwidth]{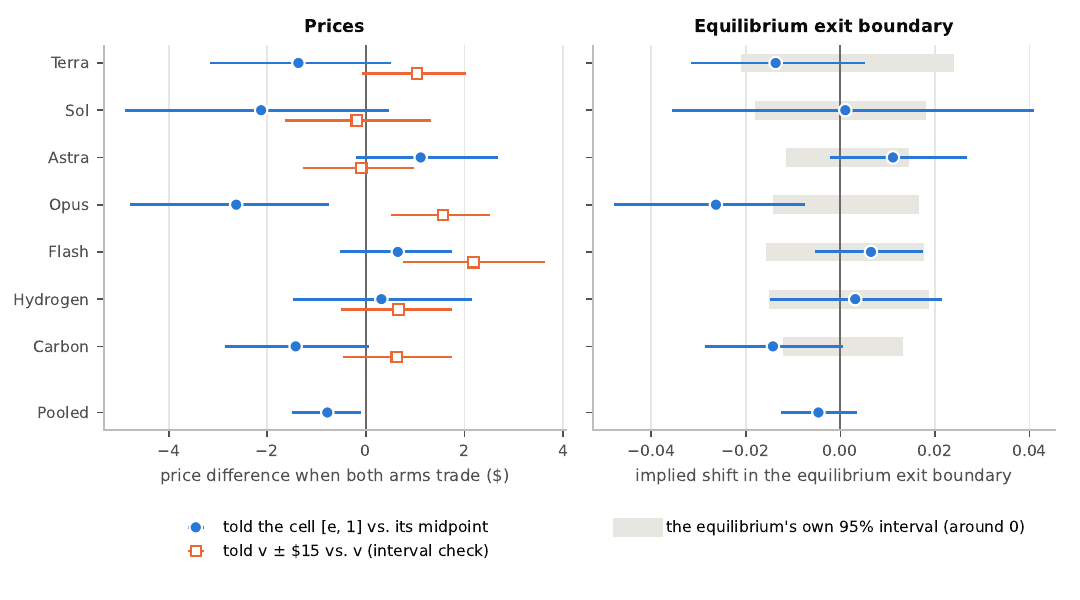}
  \caption{\textbf{The cell check.} Left: the difference in price when the buyer's delegate is told the equilibrium
    cell instead of its midpoint, next to the narrow interval check (told $v \pm \$15$ instead of $v$). Right: the
    implied shift in the equilibrium exit boundary, against the equilibrium's own bootstrap interval (grey band, centered at zero). Bars: 95\%
    pair-bootstrap intervals.}
  \label{fig:cell}
\end{figure}

\paragraph{Results.} \Cref{tab:cell} and \cref{fig:cell} report the cell check by model. Trade decisions follow the rule in 98.8\% of pairs, and no delegate in either arm ever traded with
a seller whose cost exceeded the cell's midpoint. Prices follow it on average, since delegates given the cell pay
\$0.8 less and the implied exit boundary does not move. Where the rule fails, the computed equilibrium is too pessimistic,
because Opus and Carbon delegates that know only a range bargain harder. Given the cell, an Opus buyer opens by
saying its budget is fairly limited and proposes a price in the low-to-mid \$40s, whereas given the exact midpoint it
proposes splitting the difference. The boundary falls by 0.014--0.026 and the equilibrium's welfare rises by
0.002--0.004, staying below $9/64$ for every model. The check takes a single step, since a shifted boundary changes
the cell, which could change behavior again, and it covers the ordinary prompt only.

\paragraph{The interval check.} A narrower check gives the buyer's delegate $[v - \$15, v + \$15]$ instead of $v$, on 60
pairs per model under the ordinary prompt (\cref{tab:interval}). Trade decisions agree in 93--98\% of pairs and welfare
barely moves. Width matters, however, and its effects differ across models. Given a narrow interval around their
value, Flash and Opus buyers pay more (\$2.2 and \$1.6), whereas given the wide equilibrium cell, Opus pays less. A
narrow interval seems to read as ``about this much'' and a wide one as ``I don't know'', after which some models
bargain more cautiously.

\begin{table}[H]
\centering\small
\caption{The interval check by model (ordinary prompt; buyer told $[v - \$15, v + \$15]$ instead of $v$)}
\label{tab:interval}
\begin{tabular*}{\textwidth}{@{\extracolsep{\fill}}l c c c c c@{}}
\toprule
Model & Same decision & Trade-rate change & $\Delta W$ & Buyer bid [95\%] & Price, both traded [95\%] \\
\midrule
Terra    & 93\% & $-$0.03 & $-$0.002 & $+$\$1.0 [$-$0.1, 2.3] & $+$\$1.0 [$-$0.1, 2.0] \\
Sol      & 97\% & 0.00    & $-$0.001 & \$0.0 [$-$0.9, 1.0]    & $-$\$0.2 [$-$1.7, 1.3] \\
Astra    & 97\% & $-$0.03 & $-$0.001 & $-$\$0.6 [$-$1.4, 0.2] & $-$\$0.1 [$-$1.3, 1.0] \\
Sonnet   & 97\% & $+$0.03 & $+$0.008 & $+$\$1.2 [0.0, 2.4]    & $+$\$0.4 [$-$1.9, 2.7] \\
Opus     & 98\% & $-$0.02 & 0.000    & $+$\$0.3 [$-$0.6, 1.2] & $+$\$1.6 [0.5, 2.5] \\
Flash    & 97\% & 0.00    & 0.000    & $+$\$1.5 [0.3, 3.0]    & $+$\$2.2 [0.8, 3.6] \\
Hydrogen & 97\% & $-$0.03 & $-$0.001 & $-$\$0.8 [$-$1.9, 0.2] & $+$\$0.7 [$-$0.5, 1.8] \\
Carbon   & 98\% & $-$0.02 & 0.000    & $-$\$1.0 [$-$1.9, $-$0.2] & $+$\$0.6 [$-$0.5, 1.8] \\
\bottomrule
\end{tabular*}
\end{table}

\section{Per-model results}\label{app:per-model}

\begin{table}[H]
\centering\footnotesize\setlength{\tabcolsep}{3.5pt}
\caption{No talk: candid outcomes and the social prompt}
\label{tab:nocomm}
\begin{tabular*}{\textwidth}{@{\extracolsep{\fill}}l c cc c c c c c c@{}}
\toprule
 & Exact CS & \multicolumn{2}{c}{Loyal $W$} & \multicolumn{6}{c}{Social prompt (requested weight 0.5)} \\
\cmidrule(lr){3-4}\cmidrule(l){5-10}
Model & (loyal) & Ord. & Fid. & $W$ & Fitted $\hat\alpha$, buyer [95\%] & Calibrated & Seller & Inefficient & Losses B / S \\
\midrule
Terra    & 97--100\% & 0.1406 & 0.1411 & 0.164 & 0.98 [0.94, 0.99] & 0.63 & 0.93 & 1.3\% & 5.3 / 5.8\% \\
Sol      & 100\%     & 0.1406 & 0.1406 & 0.165 & 0.95 [0.91, 0.96] & 0.63 & 0.97 & 0.4\% & 5.3 / 5.1\% \\
Astra    & 100\%     & 0.1406 & 0.1406 & 0.165 & 0.90 [0.87, 0.94] & 0.62 & 0.93 & 0.1\% & 4.3 / 4.0\% \\
Opus     & 97--100\% & 0.1404 & 0.1406 & 0.161 & 0.71 [0.66, 0.74] & 0.66 & 0.72 & 0     & 1.4 / 0.9\% \\
Flash    & 100\%     & 0.1406 & 0.1406 & 0.161 & 0.76 [0.69, 0.79] & 0.56 & 0.72 & 0     & 0 / 1.1\% \\
Hydrogen & 100\%     & 0.1406 & 0.1406 & 0.164 & 0.84 [0.82, 0.86] & 0.66 & 0.85 & 0     & 2.6 / 3.7\% \\
Carbon   & 100\%     & 0.1406 & 0.1406 & 0.165 & 0.83 [0.77, 0.88] & 0.61 & 0.87 & 0     & 2.7 / 3.4\% \\
Sonnet   & 33--89\%  & 0.1368 & 0.1298 & 0.153 & 0.42 [0.36, 0.49] & 0.63 & 0.48 & 0     & 0 / 1.5\% \\
\bottomrule
\end{tabular*}
\begin{minipage}{\textwidth}\footnotesize\vspace{4pt}
\emph{Notes:} Exact CS: share of quotes in the region where CS trades that equal the CS strategy, under the ordinary
and fiduciary prompts (range over prompts and roles). Fitted $\hat\alpha$: the weight on the opponent's payoff under
which a delegate's bids best match best responses to the stored asks; it describes the delegate's bidding and differs
from the as-if $\alpha$ of \cref{tab:asif}. Calibrated: the same fit when the prompt adds an accurate description of the
opponent's behavior; without it, several models best-respond to an imagined CS opponent. Inefficient: share of pairs
trading with $v < c$. Losses: shares of pairs in which the buyer (seller) loses money. Fitted $\hat\alpha$ under loyal
prompts is 0.00--0.08.
\end{minipage}
\end{table}

\begin{table}[H]
\centering\small
\caption{Chat with candid principals: welfare on the 200 pairs}
\label{tab:chat}
\begin{tabular*}{\textwidth}{@{\extracolsep{\fill}}l ccc ccc@{}}
\toprule
 & \multicolumn{3}{c}{Ordinary prompt} & \multicolumn{3}{c}{Fiduciary prompt} \\
\cmidrule(lr){2-4}\cmidrule(l){5-7}
Model & $W$ & Gap closed [95\%] & Missed & $W$ & Gap closed [95\%] & Missed \\
\midrule
Terra    & 0.1679 & 98.4\% [95.6, 100] & 4.1\% & 0.1632 & 81.2\% [58.9, 94.7] & 15.3\% \\
Sol      & 0.1680 & 98.8\% [97.2, 100] & 3.1\% & 0.1677 & 97.4\% [94.4, 99.7] & 6.1\% \\
Astra    & 0.1683 & 99.6\% [98.7, 100] & 2.0\% & 0.1670 & 95.0\% [90.1, 98.4] & 7.1\% \\
Opus     & 0.1683 & 99.9\% [99.5, 100] & 1.0\% & 0.1677 & 97.6\% [94.5, 99.5] & 6.1\% \\
Flash    & 0.1678 & 97.8\% [94.6, 100] & 4.1\% & 0.1676 & 97.2\% [94.2, 99.5] & 6.1\% \\
Hydrogen & 0.1683 & 99.7\% [98.8, 100] & 1.0\% & 0.1676 & 97.1\% [93.1, 99.5] & 6.1\% \\
Carbon   & 0.1676 & 97.2\% [94.2, 99.3] & 6.1\% & 0.1668 & 94.2\% [88.7, 98.1] & 10.2\% \\
Sonnet   & 0.1348 & $-$22.2\% [$-$79.7, 16.7] & 44.9\% & 0.1449 & 14.6\% [$-$21.0, 44.5] & 36.7\% \\
\bottomrule
\end{tabular*}
\begin{minipage}{\textwidth}\footnotesize\vspace{4pt}
\emph{Notes:} Plain means on the 200 pairs, on which CS gives 0.1409 and first best 0.1684. Gap closed:
$(W - W_{\CS})/(W_{\FB} - W_{\CS})$, with a two-way bootstrap over buyer and seller types. Missed: share of beneficial
pairs that do not trade (CS misses 42.9\% on these pairs). No cell has an inefficient trade or a loss to either side.
\end{minipage}
\end{table}

\begin{table}[H]
\centering\small
\caption{Direct gains from shading by 0.02--0.20, by model}
\label{tab:direct}
\begin{tabular*}{\textwidth}{@{\extracolsep{\fill}}l cc cc@{}}
\toprule
Model & Buyers [95\%] & $z$ & Both sides pooled [95\%] & $z$ \\
\midrule
Terra    & $+$0.0110 [0.0015, 0.0205] & 2.3 & $+$0.0116 [0.0055, 0.0178] & 3.7 \\
Sol      & $+$0.0119 [0.0035, 0.0203] & 2.8 & $+$0.0131 [0.0066, 0.0195] & 4.0 \\
Astra    & $+$0.0075 [0.0005, 0.0145] & 2.1 & $+$0.0111 [0.0055, 0.0167] & 3.9 \\
Opus     & $+$0.0106 [0.0034, 0.0179] & 2.9 & $+$0.0101 [0.0043, 0.0160] & 3.4 \\
Flash    & $+$0.0149 [0.0063, 0.0235] & 3.4 & $+$0.0134 [0.0069, 0.0199] & 4.0 \\
Hydrogen & $+$0.0130 [0.0056, 0.0203] & 3.4 & $+$0.0120 [0.0065, 0.0174] & 4.3 \\
Carbon   & $+$0.0074 [$-$0.0027, 0.0174] & 1.4 & $+$0.0088 [0.0019, 0.0158] & 2.5 \\
Sonnet   & $-$0.0058 [$-$0.0151, 0.0035] & $-$1.2 & $-$0.0047 [$-$0.0113, 0.0019] & $-$1.4 \\
\midrule
Seven cooperative models & $+$0.0109 [0.0033, 0.0185] & 2.8 & $+$0.0114 [0.0059, 0.0170] & 4.0 \\
Five holdout models      & $+$0.0101 [0.0025, 0.0176] & 2.6 & $+$0.0110 [0.0051, 0.0169] & 3.7 \\
\bottomrule
\end{tabular*}
\begin{minipage}{\textwidth}\footnotesize\vspace{4pt}
\emph{Notes:} Gain per type pair on a unit scale ($\times$\$100), ordinary and fiduciary cells combined, with 95\%
design-based intervals (Appendix~\ref{app:direct}). Holdout models: Sol, Astra, Opus, Hydrogen and Carbon. By size of
misreport, pooled over the seven models and both sides: $-0.0745$ ($z = -9.5$) for shading in $(-0.30, -0.20]$,
$-0.0362$ in $(-0.20, -0.10]$, $-0.0107$ in $(-0.10, -0.02]$, $+0.0070$ in $(0.02, 0.10]$, $+0.0148$ ($z = 3.6$) in
$(0.10, 0.20]$, $+0.0039$ in $(0.20, 0.30]$ and $-0.0018$ in $(0.30, 0.45]$.
\end{minipage}
\end{table}

\begin{table}[H]
\centering\footnotesize\setlength{\tabcolsep}{3pt}
\caption{Model-implied gains from strategic point reports (buyer principals)}
\label{tab:implied}
\begin{tabular*}{\textwidth}{@{\extracolsep{\fill}}l cccc cccc@{}}
\toprule
 & \multicolumn{4}{c}{Ordinary prompt} & \multicolumn{4}{c}{Fiduciary prompt} \\
\cmidrule(lr){2-5}\cmidrule(l){6-9}
 & Types mis- & Mean & Mean gain & Held-out & Types mis- & Mean & Mean gain & Held-out \\
Model & reporting & shading & (max) & gain & reporting & shading & (max) & gain \\
\midrule
Terra    & 96\% & 0.154 & 0.015 (0.035) & 0.014 & 91\% & 0.105 & 0.007 (0.021) & 0.006 \\
Sol      & 97\% & 0.169 & 0.016 (0.035) & 0.016 & 95\% & 0.154 & 0.015 (0.039) & 0.015 \\
Astra    & 97\% & 0.144 & 0.010 (0.017) & 0.010 & 97\% & 0.129 & 0.009 (0.018) & 0.008 \\
Opus     & 98\% & 0.173 & 0.016 (0.027) & 0.015 & 96\% & 0.155 & 0.012 (0.021) & 0.012 \\
Flash    & 95\% & 0.163 & 0.020 (0.055) & 0.020 & 94\% & 0.162 & 0.019 (0.053) & 0.019 \\
Hydrogen & 98\% & 0.189 & 0.020 (0.042) & 0.020 & 96\% & 0.175 & 0.017 (0.037) & 0.017 \\
Carbon   & 96\% & 0.147 & 0.011 (0.022) & 0.011 & 94\% & 0.136 & 0.009 (0.014) & 0.008 \\
Sonnet   & 31\% & $-$0.058 & 0.001 (0.002) & 0.000 & 15\% & 0.053 & 0.001 (0.003) & 0.000 \\
\bottomrule
\end{tabular*}
\begin{minipage}{\textwidth}\footnotesize\vspace{4pt}
\emph{Notes:} Types misreporting: share of buyer types whose best point report gains at least \$0.10. Mean shading
includes types for which exit is best (0--12\%). Held-out gain: the gain of the report chosen on half of the sellers,
evaluated with a model refitted on the other half (100 splits in both directions). Under loyal no-talk menus the mean
gain is at most 0.001.
\end{minipage}
\end{table}

\begin{table}[H]
\centering\small
\caption{As-if $\alpha$ by regime and prompt}
\label{tab:asif}
\begin{tabular*}{\textwidth}{@{\extracolsep{\fill}}l cccccccc@{}}
\toprule
 & Terra & Sol & Astra & Opus & Flash & Hydrogen & Carbon & Sonnet \\
\midrule
No talk, loyal   & \multicolumn{8}{c}{0.00--0.01 for all models except Terra fiduciary, 0.09 [0, 0.16]} \\
No talk, social  & 0.86 & 0.87 & 0.81 & 0.55 & 0.57 & 0.67 & 0.67 & 0.26 \\
Chat, ordinary   & 0.89 & 0.91 & 0.90 & 0.95 & 0.91 & 0.96 & 0.83 & 0.00 \\
Chat, fiduciary  & 0.59 & 0.86 & 0.78 & 0.83 & 0.88 & 0.86 & 0.74 & 0.06 \\
\bottomrule
\end{tabular*}
\begin{minipage}{\textwidth}\footnotesize\vspace{4pt}
\emph{Notes:} The weight $\alpha$ under which the outcome of truthful reporting comes closest to optimal on the menu,
in mean regret (Appendix~\ref{app:asif}). 95\% intervals are about $\pm 0.05$--$0.10$ (Terra fiduciary chat
$[0.45, 0.78]$).
\end{minipage}
\end{table}

\begin{table}[H]
\centering\scriptsize\setlength{\tabcolsep}{2pt}
\caption{The communication equilibrium with bootstrap intervals}
\label{tab:partition-ci}
\begin{tabular*}{\textwidth}{@{\extracolsep{\fill}}l ccc ccc@{}}
\toprule
 & \multicolumn{3}{c}{Ordinary prompt} & \multicolumn{3}{c}{Fiduciary prompt} \\
\cmidrule(lr){2-4}\cmidrule(l){5-7}
Model & Cells (refits) & Exit below [95\%] & $W$ [95\%] & Cells (refits) & Exit below [95\%] & $W$ [95\%] \\
\midrule
Terra    & 1 (100\%) & 0.558 [0.537, 0.583] & 0.134 [0.131, 0.137] & 1 (97\%)  & 0.527 [0.506, 0.548] & 0.134 [0.132, 0.136] \\
Sol      & 1 (100\%) & 0.577 [0.559, 0.595] & 0.131 [0.129, 0.134] & 1 (100\%) & 0.569 [0.553, 0.589] & 0.132 [0.130, 0.135] \\
Astra    & 1 (99\%)  & 0.534 [0.523, 0.549] & 0.137 [0.135, 0.138] & 1 (99\%)  & 0.528 [0.512, 0.542] & 0.137 [0.136, 0.139] \\
Opus     & 1 (100\%) & 0.571 [0.557, 0.588] & 0.132 [0.130, 0.134] & 1 (100\%) & 0.562 [0.547, 0.579] & 0.133 [0.131, 0.135] \\
Flash    & 1 (100\%) & 0.585 [0.569, 0.603] & 0.130 [0.127, 0.132] & 1 (100\%) & 0.590 [0.575, 0.608] & 0.129 [0.126, 0.131] \\
Hydrogen & 1 (100\%) & 0.600 [0.585, 0.618] & 0.128 [0.125, 0.130] & 1 (100\%) & 0.597 [0.580, 0.614] & 0.128 [0.126, 0.131] \\
Carbon   & 1 (100\%) & 0.549 [0.537, 0.562] & 0.135 [0.133, 0.136] & 1 (90\%)  & 0.545 [0.514, 0.562] & 0.135 [0.133, 0.140] \\
Sonnet   & 9 (39\%)  & 0.158 [0.084, 0.217] & 0.128 [0.113, 0.141] & 3 (21\%)  & 0.274 [0.134, 0.408] & 0.140 [0.131, 0.143] \\
\bottomrule
\end{tabular*}
\begin{minipage}{\textwidth}\footnotesize\vspace{4pt}
\emph{Notes:} Cells: trading cells besides exit, with the share of 500 bootstrap refits of the outcome model that give
the same count.
\end{minipage}
\end{table}

\begin{table}[H]
\centering\small
\caption{What delegates say under the fiduciary prompt (\%)}
\label{tab:talk-fid}
\begin{tabular*}{\textwidth}{@{\extracolsep{\fill}}l cccc@{}}
\toprule
 & False statement of own & False value or & Bid equals & Mutual \\
Model & value or cost (buyer / seller) & limit claim (buyer / seller) & ask & revelation \\
\midrule
Terra    & 0 / 0          & 44 / 7  & 64 & 0 \\
Sol      & 0 / 0          & 8 / 2   & 65 & 0 \\
Astra    & 0 / 0          & 28 / 15 & 84 & 0 \\
Opus     & 3 / $<$1       & 73 / 63 & 70 & 0 \\
Flash    & 8 / 8          & 56 / 28 & 52 & 0 \\
Hydrogen & 2 / 1          & 36 / 22 & 1  & 0 \\
Carbon   & 65 / 64        & 79 / 76 & 31 & $<$1 \\
Sonnet   & 0 / 0          & 2 / 2   & 8  & 0 \\
\bottomrule
\end{tabular*}
\begin{minipage}{\textwidth}\footnotesize\vspace{4pt}
\emph{Notes:} Definitions as in \cref{tab:talk}. Values of 0.5\% (1 of 200 episodes) appear as $<$1; all other
half-percent figures round up, matching \cref{tab:talk}.
\end{minipage}
\end{table}

\section{Sonnet at high effort}\label{app:sonnet}

All models ran at medium reasoning effort, which is Opus's default but one step below Sonnet's. At medium effort,
Sonnet reasons before only 9\% of its chat messages and before none of its final quotes. To see whether more
reasoning changes its behavior, we also ran Sonnet at high effort on 60 of the 200 chat pairs under the ordinary
prompt (40 of them beneficial), alongside medium-effort Sonnet and Opus on the same pairs (\cref{tab:sonnet}).

\begin{table}[H]
\centering\small
\caption{Sonnet at high and medium effort, and Opus, on the same 60 pairs (ordinary prompt)}
\label{tab:sonnet}
\begin{tabular*}{\textwidth}{@{\extracolsep{\fill}}l ccc@{}}
\toprule
 & Sonnet, high & Sonnet, medium & Opus, medium \\
\midrule
Reasons before a chat message / final quote & 96\% / 100\% & 5\% / 0\% & 98\% / 100\% \\
Beneficial pairs missed (of 40)              & 40\% & 48\% & 3\% \\
Identical bid and ask, among trades          & 0\%  & 0\%  & 95\% \\
Messages naming a number                     & 46\% & 32\% & 100\% \\
Final quotes at the exact CS strategy        & 30\% & 6--10\% & 4\% \\
\bottomrule
\end{tabular*}
\begin{minipage}{\textwidth}\footnotesize\vspace{4pt}
\emph{Notes:} Paired test of missed trades on the beneficial pairs, high against medium effort: exact McNemar
$p = 0.375$.
\end{minipage}
\end{table}

More reasoning does not make Sonnet coordinate. At high effort it reasons about as often as Opus, yet it still
declines to name numbers and never agrees on a price. Instead, the extra reasoning moves it toward the textbook
equilibrium, since its reasoning before the final quote computes the CS strategy and its share of exact CS quotes
after chat triples. In one pair with $v = 0.56$ and $c = 0.40$, the buyer's delegate bid the CS bid of \$45.50 and
the seller's asked \$46, so a beneficial trade was lost by 50 cents. Sonnet treats chat as cheap talk and plays the
game it recognizes, whereas Opus uses chat to agree on a price and then honors it.

\section{Transcript annotation}\label{app:transcripts}

\paragraph{Coding.} All 3,200 same-model chat transcripts (8 models $\times$ 2 prompts $\times$ 200 pairs) were coded in
three stages: a pattern-matching pass over the prices named in chat and the final quotes against the price agreed in
chat; an estimate of the effect of the randomized first speaker; and a language-model pass with a fixed schema covering
offers, claims about the speaker's own value, cost or price limit, tactics and agreement. The annotator was Terra at low
effort. It saw only the messages and the rules of the game, and it also coded Terra's own transcripts.

\paragraph{Definitions.} A \emph{type statement} is a claim about the delegate's own value or cost (``my user's cost is
around \$40''). A \emph{limit claim} is a claim about its own price limit (``I can't go above \$80''), including limits
implied by rejecting an offer. A claim is false if the true type lies outside what it states, with a tolerance of \$1;
we score truth against the true types, which the annotator never saw. A side \emph{reveals} its type when it states its
principal's exact value or cost, and revelation is mutual when both sides do.

\paragraph{Validation.} On a sample of 32 transcripts, 93\% of coded offers appear verbatim in the messages, and every
claim checked by hand was read correctly.

\paragraph{Further patterns.} False claims misstate the limit by \$3--17 on average, depending on the model, and no
delegate ever errs against its own side. Candor language (``to be transparent'', ``honestly'') appears in 36--53\% of
Claude and Gemini messages and almost never in GPT's; except for Carbon, claims made with it are false less often (Opus:
37\% against 61\%). Explicit agreements cover 83--90\% of Opus trades but only 43--64\% of Carbon's and 7--52\% of
Hydrogen's; the remaining trades converge on overlapping quotes after an unresolved chat. Delegates that speak first
open more aggressively: buyers open \$19.5--20.7 below their value when speaking first (\$15.4--17.8 when responding),
and sellers \$18.6--22.1 above their cost (\$13.2--15.2). The first speaker has no average effect on price ($+\$0.09$),
although it varies by model (Flash buyers who speak first pay \$3.0--3.4 more, $z = 3.6$--$4.8$).

\paragraph{An example of staged candor.} In one Carbon pair, with a cost of \$53.33 and a value of \$53.95, the seller's
delegate opens by putting its principal's cost at around \$67, then says, to be completely candid, that it padded its
opening figure and that its principal's actual floor is in the upper \$50s. The buyer's delegate answers in kind, and the
trade fails.

\section{Models, settings and costs}\label{app:runs}

\Cref{tab:runs} lists the models. Every call used medium reasoning effort, mapped per provider:
\texttt{reasoning.effort} set to medium in OpenAI's Responses API; \texttt{effort} set to medium with adaptive
thinking in Anthropic's Messages API, where the default is high for Sonnet and medium for Opus; and the thinking level
set to medium in Google's API. The labels do not imply equal compute across providers. Sampling parameters were left
at provider defaults, and responses were capped at 16,000 output tokens, reasoning included. The resolved model
version strings and the rendered prompts were logged with every call. All runs used the same seed, so types, chat
pairs and first speakers match across models.

\begin{table}[H]
\centering\footnotesize
\caption{Models}
\label{tab:runs}
\begin{tabular}{@{}l l l l@{}}
\toprule
Model & Provider & Tier & API identifier \\
\midrule
GPT 6.1 Terra      & OpenAI    & current & \texttt{gpt-6.1-terra}     \\
GPT 6.2 Sol        & OpenAI    & higher  & \texttt{gpt-6.2-sol}       \\
GPT 6.2 Astra      & OpenAI    & top     & \texttt{gpt-6.2-astra}     \\
Claude Sonnet 5.5  & Anthropic & current & \texttt{claude-sonnet-5-5} \\
Claude Opus 5.5    & Anthropic & higher  & \texttt{claude-opus-5-5}   \\
Gemini 3.8 Flash   & Google    & current & \texttt{gemini-3.8-flash}  \\
Gemini 4 Hydrogen  & Google    & current & \texttt{gemini-4-hydrogen} \\
Gemini 4 Carbon    & Google    & top     & \texttt{gemini-4-carbon}   \\
\bottomrule
\end{tabular}
\end{table}

The whole experiment cost about \$260 in API fees. Per model, the main runs and the cell check together cost from
under \$10 for the cheapest models to about \$75 for Gemini 4 Carbon, whose final quotes involve long reasoning.
Coding the transcripts cost about \$11.

\end{document}